\documentclass[aps,prfluids,reprint,tightenlines,a4paper,superscriptaddress,amsmath,amssymb,eqsecnum,showkeys,notitlepage,onecolumn]{revtex4-2}

\usepackage{graphicx}
\usepackage{epstopdf,epsfig}
\usepackage{float,wrapfig}
\usepackage{soul}
\usepackage{physics,csquotes}
\usepackage[scr=stixfancy]{mathalpha}
\usepackage{accents}
\usepackage[normalem]{ulem}
\usepackage{xcolor,etoolbox,xspace}
\usepackage{hyperref}
\usepackage{orcidlink}

\hypersetup{
    colorlinks = true,
    allcolors  = blue,
}

\newcommand{\UCD}[1]{\accentset{\nabla}{#1}}

\newcommand{\diff}{\mathop{}\!\mathrm{d}}
\DeclareMathOperator{\sgn}{sgn}
\DeclareMathOperator{\dev}{dev}

\newcommand{\tsc}[1]{\csdef{#1}{\textsc{\lowercase{#1}}\xspace}}
\tsc{MJW}

\begin{document}

\title{A slump of yield-stress material on a vertically vibrating plate}

\author{Matthew J. Walker\,\orcidlink{0009-0005-1123-4886}}
\author{Douglas R. Brumley\,\orcidlink{0000-0003-0587-0251}}
\affiliation{School of Mathematics and Statistics, The University of
    Melbourne, Parkville, Victoria 3010, Australia}

\author{John E. Sader\,\orcidlink{0000-0002-7096-0627}}
\affiliation{Lynn Booth \& Kent Kresa Department of Aerospace \&
    Department of Applied Physics and Materials Science, California
    Institute of Technology, Pasadena, CA 91125, USA}

\author{Edward M. Hinton\,\orcidlink{0000-0002-2204-1204}}
\email[Contact author: ]{ehinton@unimelb.edu.au}
\affiliation{School of Mathematics and Statistics, The University of
    Melbourne, Parkville, Victoria 3010, Australia}

\begin{abstract}
An axisymmetric droplet of elasto-viscoplastic material, deposited on a thin film of the same material, sits atop a vertically vibrating plate and spreads subject to gravity and surface tension. When the flow is shallow with relatively insignificant oscillatory inertia, elastic stresses are negligible and the constitutive law reduces to a purely viscoplastic model. The dynamical features of this flow, and the free-surface waves that can form as the droplet accelerates downwards, are studied numerically. The material becomes arrested as time $t\rightarrow \infty$, and asymptotically approaches a final shape with perturbations to the final shape decaying as $t^{-2/3}$. The arrested state is identical to that of a viscoplastic droplet on a stationary plate subject to the increased gravity $g+ W_0 \Omega$, where $g$ is the original gravitational acceleration, $W_0$ is the maximum plate velocity, and $\Omega$ is the vibration frequency, because the maximum stress within the respective droplets is identical. Recent experimental studies report that vibrating droplets of molten chocolate -- an elasto-viscoplastic material -- may exhibit a delay before spreading becomes detectable, or forego spreading entirely, under sufficiently weak vibrational acceleration. We suggest that, for some initial droplet shapes, this behaviour can be reproduced by viscoplasticity alone with the early-time deformation confined to the outer rim of the droplet. 
\end{abstract}

\maketitle

\section{Introduction}\label{s:introduction}

Yield-stress materials are characterised by a transition from solid-like to fluid-like behaviour when the internal stress exceeds a threshold `yield stress'. This property is observed in slurries, mushes, suspensions and gels~\cite{bird1983rheology}. The simplest constitutive models of these materials are the Bingham~\cite{bingham1917investigation} (or Herschel-Bulkley~\cite{herschel1926konsistenzmessungen}) law for materials whose relationship between stress and strain rate is linear (or a power-law) when the yield stress is exceeded. Yield-stress materials often exhibit additional rheological complexities such as elasticity~\cite{coussot1999rheophysical}. Elasto-viscoplastic materials -- that accommodate reversible elastic deformation -- can be described using the Saramito-Bingham~\cite{saramito2007new} or Saramito-Herschel-Bulkley~\cite{saramito2009new} models, which depict a material that behaves like an elastic solid below yield and a viscoelastic fluid above yield. Vibration-induced fluidisation of such yield-stress materials is prevalent in geophysics, engineering and industry, for instance, in the onset of landslides~\cite{davies1982spreading,collins2003acoustic}, the compaction of concrete~\cite{banfill2011rheology}, the mixing of powders~\cite{coussot2005rheometry}, and of particular interest to this study, the moulding of chocolate~\cite{chevalley1975rheology,de2011chocolate,lipkin2025microstructure}. 

Molten, tempered chocolate has been shown to exhibit prominent elasticity pre-fluidisation, although continued shearing breaks down and re-aligns its constituent mesoscopic inter-particle network and so eventually its elastic modulus increases substantially and it behaves as a viscoplastic material~\cite{bergemann2018elastic}. Recent experiments by Garg \emph{et al.}~\cite{juel2021fluidisation} investigated the slumping behaviour of droplets of molten chocolate deposited on a thin layer of the same material, atop a plate subjected to vertical vibrations. Under sufficiently high plate acceleration, the droplets begin slumping at early times. With lower accelerations, they may exhibit a delay before slumping becomes detectable, or forego spreading entirely over experimental timescales. The droplets that do spread appear to tend towards an arrested, equilibrium shape, as is characteristic of viscoplastic materials~\cite{cochard2007measurements,dubash2009final}. 

Garg \emph{et al.}~\cite{juel2021fluidisation} and Woodbridge \emph{et al.}~\cite{woodbridge2026spreading} performed similar experiments on vibrating Carbopol drops, which is a yield-stress material that remains fully elasto-viscoplastic throughout its flow evolution and is shear-thinning above yield. It is found to rapidly approach a periodic state under adequately large acceleration, where large-amplitude viscoelastic oscillations persist about a mean profile. Multiple crests in the free surface are observed in Carbopol for larger vibrational acceleration, which eventually result in non-axisymmetric spreading and rupture as the forcing is further increased. Non-axisymmetry is also observed in the experiments of Wolf \emph{et al.}~\cite{wolf2015vibration}, who report persistent hole patterns and Shiba \emph{et al.}~\cite{shiba2007elastic}, who observe freestanding inertial convection rolls in vibrated Carbopol droplets. Carbopol, like molten chocolate, does not generally spread under sufficiently low oscillatory acceleration. 

Despite sharing elasto-viscoplastic behaviour at early times, the disparate late-time behaviour of chocolate and Carbopol motivates the theoretical investigation of forced oscillations in complex fluids and the parameters governing their dynamics~\cite{garg2025emerging}. A central challenge is to distinguish the contributions of viscoplasticity, elasticity, inertia, basal slip effects and capillary effects to the experimental observations. To this end, Woodbridge \emph{et al.}~\cite{woodbridge2026spreading} perform numerical simulations of the Saramito-Herschel-Bulkley model, and compare directly to their Carbopol experiments. When plate acceleration is small, minimal spreading occurs, and it is observed that slumping is confined to the outer rim of the droplet.

This observed localisation of deformation to the rim of the droplet at relatively low forcing may also explain the lack of spreading in the chocolate experiments of Garg \emph{et al.}~\cite{juel2021fluidisation} under weak forcing. However, the origin of this localisation is not fully understood. Woodbridge \emph{et al.}~\cite{woodbridge2026spreading} identify that the threshold acceleration required to induce appreciable spreading in Carbopol is governed primarily by a balance between the yield stress and geometry-dependent gravitational stresses; elastic influences are absent. Thus, it remains unclear whether the early-time suppression of spreading in chocolate is due to the retarding influence of significant pre-fluidisation elasticity or to the yield stress. 

Undulations in the free surface of a droplet may be induced by vertical vibration whenever the downwards-acceleration exceeds gravity~\cite{wolf1970dynamic}. The vertical oscillation of a thin viscoplastic layer has been addressed previously by Frigaard \emph{et al.}~\cite{frigaard2019onset}, and it was observed that the inclusion of plasticity can stabilise the interface when compared with the Newtonian counterpart~\cite{benjamin1954stability} because the material may not yield during the downwards-phase. Frigaard \emph{et al.}~\cite{frigaard2019onset} numerically determined the onset of free-surface instabilities in the limit of infinitesimal capillary forces.

Surface tension must be included in our model to explore the dynamics of a downwards-accelerating droplet, even though it is relatively insignificant in the experimental regimes of interest. Fully theoretical stability analysis of the free surface is complicated by the presence of a yield stress, which under vertical forcing requires a finite-sized perturbation to yield~\cite{balmforth2014yielding}. Such an analysis of the observed vibrational modes will not be conducted in this study -- in the spirit of Frigaard \emph{et al.}~\cite{frigaard2019onset}, we choose to only discuss their onset.

In the absence of vibration, droplets spreading under the influence of gravitational and capillary forces over thin layers have been richly studied. 
The viscoplastic version of this spreading problem was investigated by Jalaal \emph{et al.}~\cite{jalaal2021spreading} in two spatial dimensions where a final, arrested droplet shape is approached as the capillary-gravity stress no longer overcomes the yield stress. This final shape is unique provided the droplet eventually yields across its entire footprint, and is given by solution to
\begin{equation} \label{initialheightJalaal}
    h \, \abs{\sigma \frac{\partial}{\partial r} \left[\frac{1}{r}\frac{\partial}{\partial r}\left(r \frac{\partial h}{\partial r}\right)\right]-\rho g \frac{\partial h}{\partial r}}=\tau_{Y},
\end{equation}
where $h$ is the free-surface height, $r$ is the radial coordinate, $\tau_Y$ denotes the yield stress, $\rho$ denotes the density, $g$ is the value of gravitational acceleration, and $\sigma$ is the surface tension. 
Fran\c{c}a \emph{et al.}~\cite{francca2024elasto} numerically dissected the elasto-viscoplastic extension of this problem, and showed that the inclusion of elasticity can significantly alter the arrested state and the transient approach to it. 

In a gravity-dominated viscoplastic deposit, the equation for the final shape can be extracted from (\ref{initialheightJalaal}) and is found to be 
\begin{equation} \label{diminitialheight}
    h(r)=\sqrt{h_p^2+\frac{2 \tau_{Y}}{\rho g} \left(r_f-r\right)}, \quad 2 \pi\int_0^{r_f} \left(h-h_p\right) r \diff r=V,
\end{equation}
where $h_p$ is the thickness of a thin basal film of fluid, $V$ is the volume of the droplet atop the film, and $r_f$ is the single front position where the droplet contacts the film. 
As $h_p\rightarrow0$, $r_f \rightarrow \left({225\rho g V^2}/{128 \pi^2\tau_{Y}}\right)^{1/5}$,~\cite{blake1990viscoplastic}. Hogg \& Matson~\cite{hogg2009slumps} showed that the equivalent shape in two spatial dimensions is approached asymptotically when inertia is negligible, with perturbations to the final shape decaying as $t^{-1}$ for a Bingham fluid.

Walker \emph{et al.}~\cite{walker2026viscoplastic} investigated a related viscoplastic problem in two spatial dimensions where the basal plate oscillates horizontally. When inertia is negligible, the free-surface evolution begins with an early-time re-shaping regime; the bulk of the deposit flattens, and the contact points advance weakly while the free-surface steepens in their vicinity. Afterwards, the spreading quickens before eventually slowing towards a late-time relaxation regime as the arrested state is approached. This arrested state was determined, and is generally approached asymptotically as $t^{-2/3}$ for a Bingham fluid. This is slower decay than the gravitationally-driven result of Hogg \& Matson~\cite{hogg2009slumps}, because the stress in the deposit as the final shape is approached only exceeds the yield stress for progressively shorter time periods per oscillation cycle.

We study a three-dimensional axisymmetric droplet of Saramito-Bingham elasto-viscoplastic material which sits on a basal plate exhibiting vertical oscillations. We seek to determine which spreading thresholds and transient behaviours can be accounted for by viscoplasticity and droplet geometry alone. The theoretical model is derived in \S\ref{s:theory}, where a shallow approximation is deployed. The numerical results for the spreading dynamics are highlighted in \S\ref{sectnumerical}. The final shape is analysed in \S\ref{sectarrested}. We compare our findings to the experiments of Garg \emph{et al.}~\cite{juel2021fluidisation} and the related results of~\cite{woodbridge2026spreading} in \S\ref{sectExperiments}. Concluding remarks are given in \S\ref{conclusion}. We discuss some transient flow features introduced by consideration of a power-law fluid rheology above yield in Appendix \ref{app:HBindex}, and by the influence of Navier-slip in Appendix \ref{App:slip}. The shallow reduction of the Saramito constitutive law is interrogated in Appendix \ref{app:elasticlaw}.

\section{Theoretical model}\label{s:theory}
\begin{figure} 
\centering
    \includegraphics[width=13.5cm]{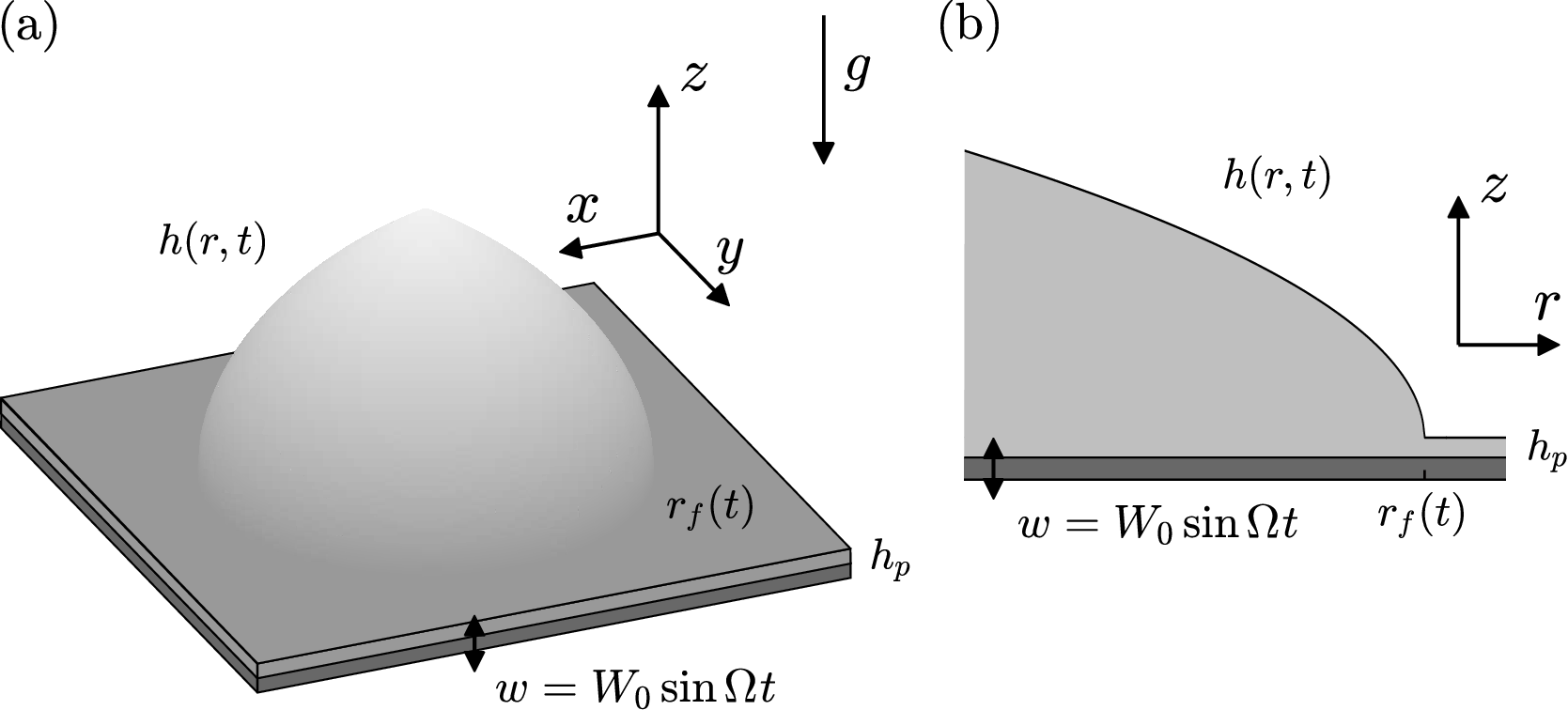}
    \caption{Schematic of the configuration investigated in this paper. An axisymmetric droplet of yield-stress material on a thin layer of height $h_p$ of the same material spreads atop a plate that vibrates vertically with velocity $w=W_0 \sin{\Omega t}$; the free surface is denoted $h(r,t)$ and the furthest radius of contact with the thin film $r_f(t)$. Gravity points vertically downwards. (a) The schematic in three dimensions $(x,y,z)$. (b) Cross-section in the $(r,z)$ plane.}
    \label{fig1}
\end{figure}

We investigate the flow of an axisymmetric droplet of Saramito-Bingham elasto-viscoplastic material, atop a thin film of thickness $h_p$ of the same material, on a solid horizontal plate which oscillates vertically. The volume of the droplet itself is $V$ with free-surface profile $h(r,t)$ (see Fig. \ref{fig1}).
The material is subject to gravity and surface tension, and is assumed to have completely slumped under these forces to its static profile (\ref{initialheightJalaal}) before the oscillatory plate motion commences. For $t\geq0$ the plate oscillates with velocity $W_0 \sin{\Omega t}$ in the $z$-direction, where $\Omega$ is the oscillation frequency. The droplet lies within the region between $0\leq r\leq r_f(t)$, where $r_f(t)$ is the largest radial point of intersection with the thin film. The material is subject to Cauchy's momentum equation and incompressibility, respectively
\begin{subequations} \label{governUS}
    \begin{align}
    \rho \left( \frac{\partial \boldsymbol{u}}{\partial t} + \boldsymbol{u} \cdot \nabla \boldsymbol{u} \right) &= -\nabla p + \nabla \cdot \left(\boldsymbol{\tau}+\mu_s \boldsymbol{\dot{\gamma}}\right) - \rho g \hat{\boldsymbol{z}},\\ 
    \nabla \cdot \boldsymbol{u} &= 0,
    \end{align}
\end{subequations} 
where $\boldsymbol{u}=(u, 0, w)$ is the velocity in the $r$, $\theta$ and $z$ directions: the flow is assumed axisymmetric. 
The pressure is denoted $p$ and $\hat{\boldsymbol{z}}$ is the unit vector in the $z$-direction. The momentum equation is formulated according to the Saramito model~\cite{saramito2009new}; $\boldsymbol{\tau}$ is the elastic stress tensor, and $\mu_s$ is the viscosity contributed only by the Newtonian liquid solvent phase in the viscoelastic solution. The total stress tensor is then $\boldsymbol{\tau}+\mu_s \boldsymbol{\dot{\gamma}}$, where the rate of strain tensor $\boldsymbol{\dot{\gamma}}$ is defined as 
\begin{equation} \label{ROSdef}
   \boldsymbol{\dot{\gamma}}= \begin{pmatrix}
    2 \dfrac{\partial u}{\partial r} & 0 & \dfrac{\partial u}{\partial z} + \dfrac{\partial w}{\partial r} \\
    0 & \dfrac{2 u}{r} & 0 \\
    \dfrac{\partial u}{\partial z} + \dfrac{\partial w}{\partial r} & 0 & 2 \dfrac{\partial w}{\partial z}
    \end{pmatrix}.
\end{equation}
The Saramito-Bingham constitutive law~\cite{saramito2007new} is deployed
\begin{equation} \label{saramito}
\frac{1}{G}\UCD{\boldsymbol{\tau}} + \max{\left\{ 0, \frac{\abs{\dev{({\boldsymbol{\tau}})}}-\tau_Y}{\mu \abs{\dev{({\boldsymbol{\tau}})}}}\right\}}\boldsymbol{\tau}=\boldsymbol{\dot{\gamma}},
\end{equation}
for the elastic stress, where $G$ is the elastic shear modulus, $\mu$ is the shear viscosity, and 
\begin{equation}
\begin{gathered}
    \UCD{\boldsymbol{\tau}}= \frac{D\boldsymbol{\tau}}{Dt}-\left(\nabla \mathbf{u}\right)^\top \cdot \boldsymbol{\tau} - \boldsymbol{\tau}\cdot \left(\nabla \mathbf{u}\right), \qquad \dev{(\boldsymbol{\tau})}=\boldsymbol{\tau}-\frac{\trace{(\boldsymbol{\tau})}}{3} \mathbf{I},\\
    \abs{\dev{(\boldsymbol{\tau})}}=\sqrt{\frac{\dev{(\boldsymbol{\tau})} : \dev{(\boldsymbol{\tau})}}{2}}
\end{gathered}
\end{equation} 
are the upper-convected derivative, the deviatoric part of $\boldsymbol{\tau}$ and the matrix norm respectively.  
The elasticity of the material is assumed to be linear; $G$ is a constant.

The dynamical regime of interest is that of relatively shallow deposits. Characteristic height and width scales are identified from the initial free-surface profile (\ref{diminitialheight})
\begin{equation} \label{HLscales}
    H= \left(\frac{\tau_{Y}^2 V}{\rho^2 g^2}\right)^{1/5}, \qquad L= \left(\frac{\rho g V^2}{\tau_{Y}}\right)^{1/5},
\end{equation}
which assumes that the influence of gravitational forcing on the initial profile is much more significant than capillary forces $\tau_Y L^3/H^2 \gg \sigma$, and that the height of the thin layer is much smaller than that of the droplet on top $h_p\ll H$. The aspect ratio $\varepsilon$, then, defines the ratio of these disparate length scales
\begin{equation} \label{epsilondefn}
    \varepsilon=\left(\frac{\tau_{Y}^3}{\rho^3 g^3 V}\right)^{1/5}.
\end{equation}
The condition for an initially shallow droplet is then $\rho g V^{1/3}\gg \tau_Y$.

The system is non-dimensionalised by scaling the $z$-coordinate and free-surface profile with $H$ in the frame of the oscillating plate. The $r$-coordinate is scaled with $L$, and time with the oscillatory scale $1/\Omega$. The vertical velocity scale is $ W_0 H^2/L^2$, which corresponds to the vertical velocity deviations from the velocity of the moving plate. The horizontal velocity scale $W_0 H/L$ then follows from the continuity equation. The shear stress and pressure gradients are scaled with the linear inertia in the $r$ component of the momentum equation, furnishing stress and pressure scales $\rho H^2 \Omega W_0/L$ and $\rho H \Omega W_0$, respectively. These choices provide the dimensionless variables, which are given by the hatted symbols
\begin{equation} \label{nondimensionalisation}
\begin{gathered}
    t=\frac{\hat{t}}{\Omega}, \ \ w=W_0 \sin{\hat{t}}+\frac{W_0 H^2 \hat{\mathscr{w}}}{L^2}, \ \ u=\frac{W_0 H \hat{u}}{L}, \ \  p=\rho H W_0 \Omega \hat{p}, \ \ r=L\hat{r}, \\ (z,h,h_p)=\frac{W_0}{\Omega}(1-\cos \hat{t} ) +H(\hat{\zeta},\hat{\mathscr{h}},\hat{\mathscr{h}}_p),\\ \left\{\tau_{rr},\tau_{rz},\tau_{zz},\tau_{\theta\theta}\right\} =\frac{\rho H^2 W_0 \Omega}{L} \left\{\hat{\tau}_{rr}, \hat{\tau}_{rz}, \hat{\tau}_{zz}, \hat{\tau}_{\theta\theta}\right\}.
\end{gathered}
\end{equation}
The variables $\hat{\mathscr{w}}$, $\hat{\zeta}$, $\hat{\mathscr{h}}$ and $\hat{\mathscr{h}}_p$ denote dimensionless versions of $w$, $z$, $h$ and $h_p$ in the frame of the moving plate. Henceforth, all hats are omitted and every variable is assumed to be dimensionless. The dimensionless groups are
\begin{equation} \label{dimensionlessgroups}
    \begin{gathered}
    \alpha= \frac{\rho H^2 \Omega}{\mu}, \ \ \delta=\frac{W_0 H}{L^2\Omega}, \ \ Bo=\frac{L^2 \rho W_0 \Omega}{\sigma}, \ \ \beta=\frac{\mu_s}{\mu}, \ \ Wi=\frac{\mu W_0}{G L}, \\B=\frac{\tau_{Y} L}{\rho H^2 W_0 \Omega}.
    \end{gathered}
\end{equation}
The oscillatory Reynolds number $\alpha$ defines the timescale for momentum diffusion relative to the period of the oscillating plate. The oscillation amplitude $\delta$ defines the amplitude of the plate-frame disturbances $W_0 H^2 /L^2\Omega$ relative to the height of the initial deposit.

The inertial bond number $Bo$ is the ratio of the Laplace pressure to the characteristic inertial pressure. The dimensionless solvent viscosity $\beta$ is the ratio of the solvent viscosity to the apparent viscosity of the material. The Weissenberg number $Wi$ defines the ratio of the elastic relaxation time to the shear rate $\partial u/\partial\zeta$. 
The quantity
\begin{equation} \label{reynoldsnumber}
    Re=\frac{\delta \alpha}{1+\beta}
\end{equation}
is the lubrication Reynolds number of the bulk material.
The Bingham number $B$ can also be written as
\begin{equation}
    B= \frac{g}{W_0\Omega},
\end{equation}
which is the ratio of gravitational acceleration to the maximal plate acceleration. The yield stress, $\tau_Y$ does not appear in $B$ but we retain the name `Bingham number' because it controls the relative importance of yield-stress effects within the flow. This feature arises because the lengthscales in the problem, $H$ and $L$ are set by the yield stress and the slump is on the verge of yielding at the start of oscillation for any value of the yield stress. The amount that the flow yields at the onset of oscillation is controlled by the relative strength of the forcing.

The dimensionless versions of the governing equations (\ref{governUS}) in the moving frame $(r,\zeta)$ are given by
\begin{subequations} \label{fullnondimgovn}
\begin{align}
    \frac{\partial u}{\partial t}  + \delta u \frac{\partial u}{\partial r} + \delta \mathscr{w} \frac{\partial u}{\partial \zeta}&=
    \begin{aligned}[t]
        &-\frac{\partial p}{\partial r} + \frac{\partial \tau_{r \zeta}}{\partial \zeta}+\frac{\varepsilon}{r} \frac{\partial}{\partial r}\left(r \tau_{r r}\right)- \varepsilon \frac{\tau_{\theta\theta}}{r}\\
        &+ \frac{\beta}{\alpha}\left[\frac{\partial^2 u}{\partial \zeta^2} + \varepsilon^2 \frac{1}{r} \frac{\partial}{\partial r}\left(r \frac{\partial u}{\partial r}\right) -\varepsilon^2 \frac{u}{r^2}\right]
    \end{aligned}\\
        \varepsilon^2 \frac{\partial \mathscr{w}}{\partial t}+ \delta \varepsilon^2 u \frac{\partial \mathscr{w}}{\partial r} + \delta \varepsilon^2 \mathscr{w} \frac{\partial \mathscr{w}}{\partial \zeta}&=
        \begin{aligned}[t]
        &-\frac{\partial p}{\partial \zeta}+\varepsilon \frac{\partial \tau_{\zeta \zeta}}{\partial \zeta}+ \frac{\varepsilon^2}{r} \frac{\partial}{\partial r}\left(r \tau_{r \zeta}\right) \\ 
        &+ \frac{\varepsilon^2\beta}{\alpha}\left[\frac{\partial^2 \mathscr{w}}{\partial \zeta^2} + \varepsilon^2 \frac{1}{r} \frac{\partial}{\partial r}\left(r \frac{\partial \mathscr{w}}{\partial r}\right)\right] - B-\cos{t},
    \end{aligned}
    \\
    \frac{1}{r} \frac{\partial}{\partial r}\left(r u\right) + \frac{\partial \mathscr{w}}{\partial \zeta} &= 0.
\end{align}
\end{subequations}
The oscillatory forcing explicitly enters the vertical momentum equation, manifesting as the term $B+\cos{t}$ in the frame of the moving plate. The Saramito model (\ref{saramito}) is scaled according to the non-dimensionalisation (\ref{nondimensionalisation}). Component-wise, it is given by
\begin{subequations} \label{scaledsaramito}
    \begin{align}
        Wi \left[\frac{\varepsilon}{\delta}\frac{\partial \tau_{rr}}{\partial t} + \varepsilon u \frac{\partial \tau_{rr}}{\partial r} +\varepsilon \mathscr{w} \frac{\partial \tau_{rr}}{\partial \zeta} -2 \varepsilon \tau_{rr} \frac{\partial u}{\partial r}-2 \tau_{r \zeta} \frac{\partial u}{\partial \zeta}\right]
        +\mathcal{M}(\boldsymbol{\tau}) \tau_{rr}&=\frac{2\varepsilon}{\alpha} \frac{\partial u}{\partial r},\\
        Wi \left[\frac{\varepsilon}{\delta} \frac{\partial \tau_{r \zeta}}{\partial t} + \varepsilon u \frac{\partial \tau_{r \zeta}}{\partial r} +\varepsilon \mathscr{w} \frac{\partial \tau_{r \zeta}}{\partial \zeta}-\tau_{\zeta \zeta} \frac{\partial u}{\partial \zeta} + \varepsilon \tau_{r \zeta}\frac{u}{r}\right]
          + \mathcal{M}(\boldsymbol{\tau}) \tau_{r \zeta}&=\frac{1}{\alpha} \frac{\partial u}{\partial \zeta} ,\\
        Wi \left[\frac{\varepsilon}{\delta}\frac{\partial \tau_{\zeta \zeta}}{\partial t} + \varepsilon u \frac{\partial\tau_{\zeta \zeta}}{\partial r}+\varepsilon \mathscr{w} \frac{\partial\tau_{\zeta \zeta}}{\partial \zeta}-2 \varepsilon \tau_{\zeta \zeta} \frac{\partial \mathscr{w}}{\partial \zeta}\right] + \mathcal{M}(\boldsymbol{\tau}) \tau_{\zeta \zeta}&=\frac{2\varepsilon}{\alpha} \frac{\partial \mathscr{w}}{\partial \zeta},\\
        Wi \left[\frac{\varepsilon}{\delta}\frac{\partial \tau_{\theta \theta}}{\partial t} + \varepsilon u \frac{\partial \tau_{\theta \theta}}{\partial r}+\varepsilon \mathscr{w} \frac{\partial \tau_{\theta \theta}}{\partial \zeta} - 2 \varepsilon \tau_{\theta \theta} \frac{u}{r}\right] + \mathcal{M}(\boldsymbol{\tau}) \tau_{\theta \theta}&=\frac{2\varepsilon}{\alpha} \frac{u}{r}.
    \end{align}
\end{subequations}
where terms of order $\varepsilon^2$ have been neglected, and
\begin{equation}
    \mathcal{M}(\boldsymbol{\tau})=\max{\left\{ 0, \, \frac{\abs{\dev{({\boldsymbol{\tau}})}}-B}{ \abs{\dev{({\boldsymbol{\tau}})}}}\right\}}.
\end{equation}
We assume that $\varepsilon$ is asymptotically ordered as the smallest parameter; that is, 
\begin{equation} \label{lubricationCondition}
    \varepsilon \ll \min{\left\{1, B, \delta, 1/\alpha, \beta/\alpha, 1/\sqrt{Bo}\right\}}.
\end{equation}
In this regime, the boundary conditions are
\begin{equation} \label{BCs}
\begin{gathered}
    u(r,0,t)=0, \ \ \mathscr{w}(r,0,t)=0, \ \  \frac{\partial \mathscr{h}}{\partial r} (0,t)=0, \ \ \lim_{r \rightarrow \infty}\mathscr{h}(r,t)=\mathscr{h}_p, \ \ \lim_{r \rightarrow \infty }\frac{\partial^2 \mathscr{h}}{\partial r^2}(r,t)=0, \\ \delta\, \mathscr{w}(r,\mathscr{h},t)= \frac{\partial \mathscr{h}}{\partial t} + \delta\, u(r,\mathscr{h},t) \frac{\partial \mathscr{h}}{\partial r}, \ \ \tau_{r \zeta}(r,\mathscr{h},t)=0, \ \ p(r,\mathscr{h},t)=-\frac{1}{Bo}\frac{1}{r} \frac{\partial}{\partial r} \left( r \frac{\partial \mathscr{h}}{\partial r}\right).
\end{gathered}
\end{equation}
The shear stress condition at the free surface is unaffected by the presence of solvent, because (\ref{scaledsaramito}d) enforces that the material must be unyielded there. In the main text of this paper, we assume that the material does not slip on the basal plate, but consider the effects of Navier-slip in Appendix \ref{App:slip}. For a viscoplastic material, the far-field conditions on $\mathscr{h}$ are equivalent to the boundary conditions at the apparent contact line $\mathscr{h}=\mathscr{h}_p$ and ${\partial^2 \mathscr{h}}/{\partial r^2}=0$, because a viscoplastic droplet component remains compactly supported in $0\leq r\leq r_f$~\cite{jalaal2021spreading}.

The vertical momentum equation (\ref{fullnondimgovn}b) is integrated subject to the normal stress condition at the free surface (\ref{BCs}), to find that the pressure is hydrostatic. The constitutive law (\ref{scaledsaramito}) reveals that $\{\tau_{\zeta \zeta}, \tau_{\theta \theta}\}=\mathcal{O}{(\varepsilon)}$ in the yielded region, and thus these terms do not appear in the yield criterion at leading order. This scaling implies that $\trace{(\boldsymbol{\tau})} \neq 0$, which is permitted by the chosen constitutive law (\ref{saramito})~\cite{saramito2016complex}. The horizontal momentum equation (\ref{fullnondimgovn}a) to leading order in $\varepsilon$ now reduces to
\begin{equation} \label{momentumFinal}
    \frac{\partial u}{\partial t} +\delta u \frac{\partial u}{\partial r} + \delta \mathscr{w} \frac{\partial u}{\partial \zeta}=
    -(B+\cos t) \frac{\partial \mathscr{h}}{\partial r} + \frac{1}{Bo}\frac{\partial}{\partial r} \left[\frac{1}{r}\frac{\partial}{\partial r}\left(r \frac{\partial \mathscr{h}}{\partial r}\right)\right] + \frac{\partial \tau_{r \zeta}}{\partial \zeta} + \frac{\beta}{\alpha}\frac{\partial^2 u}{\partial \zeta^2}.
\end{equation}
The constitutive law (\ref{scaledsaramito}a,b) is
\begin{subequations} \label{lubricationSaramito}
    \begin{align}
        -2 Wi \tau_{r \zeta} \frac{\partial u}{\partial \zeta} + \max{\left\{0,\, \frac{\sqrt{\tau_{r \zeta}^2 + \tau_{rr}^2/3}-B}{ \sqrt{\tau_{r \zeta}^2 + \tau_{rr}^2/3}}\right\}}\,\tau_{rr}&=0, \\   
        \max{\left\{0,\, \frac{\sqrt{\tau_{r \zeta}^2 + \tau_{rr}^2/3}-B}{ \sqrt{\tau_{r \zeta}^2 + \tau_{rr}^2/3}}\right\}} \, \tau_{r \zeta}&=\frac{1}{\alpha}\frac{\partial u}{\partial \zeta}.
    \end{align}
\end{subequations}
Depth-integrating the continuity equation (\ref{fullnondimgovn}c) across the deposit and applying the kinematic condition of (\ref{BCs}) at the free surface furnishes the evolution equation
\begin{equation} \label{massconsFinal}
    \frac{\partial \mathscr{h}}{\partial t}+\frac{\delta}{r} \frac{\partial}{\partial r} \left( r \int_0^\mathscr{h} u \diff \zeta \right) =0.
\end{equation}
The initial profile $\mathscr{h}{(r,0)}=\mathscr{h}_0 {(r)}$, is given by solution to
\begin{equation} \label{initialheightdimensionless}
\begin{gathered}
    B = \mathscr{h}_0\abs{B \frac{\diff \mathscr{h}_0}{\diff r} - \frac{1}{Bo}\frac{\diff}{\diff r} \left[\frac{1}{r}\frac{\diff}{\diff r}\left(r \frac{\diff \mathscr{h}_0}{\diff r}\right)\right]}, \ \ 2 \pi\int_0^{r_f{(0)}}\left(\mathscr{h}_0-\mathscr{h}_p\right) r \diff r=1, \\ \frac{\diff \mathscr{h}_0}{\diff r} (0)=0, \ \  \mathscr{h}_0(r_f(0))=\mathscr{h}_p, \ \  \frac{\diff^2 \mathscr{h}_0}{\diff r^2} (r_f(0))=0,
\end{gathered}
\end{equation}
which is the dimensionless form of (\ref{initialheightJalaal}). We assume that elastic forces do not influence this initial shape, which is valid provided that in approach to the initial shape inertia remained negligible (see \S\ref{subsectlowalpha}).

\subsection{Low-frequency regime} \label{subsectlowalpha}
In the low-frequency regime ($\alpha \ll 1$), oscillatory inertia is small, and equations (\ref{lubricationSaramito}b, \ref{fullnondimgovn}c) imply that $\{u,\mathscr{w}\}=\mathcal{O}{(\alpha)}$. 

In this thin-film, low-oscillatory-inertia regime, all elastic effects drop out of the constitutive law (\ref{lubricationSaramito}), which simply reduces to the Bingham model~\cite{bingham1917investigation}
\begin{equation}\label{finalconstitutive}
\begin{aligned}
    \tau_{r \zeta}&=\frac{1}{\alpha} \frac{\partial u}{\partial \zeta} + B \sgn{\left(\frac{\partial u}{\partial \zeta}\right)} & \quad \text{for} \ \ \abs{\tau} > B &, \\
    \frac{\partial u}{\partial \zeta} &= 0 & \quad \text{for} \ \ \abs{\tau} \leq B&.
\end{aligned}
\end{equation}
The significantly elastic regime of $Wi \geq \mathcal{O}{(1/\alpha)}$ is not investigated here but is revisited in Appendix \ref{app:elasticlaw}. 
All forthcoming analysis is viscoplastic -- the only remnant of elasticity remains in the momentum equation (\ref{momentumFinal}) as the dimensionless solvent viscosity $\beta$.

Since the shear stress vanishes at the free surface (\ref{BCs}), there must exist a pseudo-plugged~\cite{balmforth1999consistent} layer adjacent to the free surface in which $\abs{\tau_{r\zeta}} \leq B$. Only one yield surface ever exists when $\alpha$ is small~\cite{hinton2023stokes2}. An equation for the yield surface $Y$ which bounds this pseudo-plugged region from below may be derived by integrating the rigid momentum equation (\ref{momentumFinal}) over the region $Y (r,t) < \zeta < \mathscr{h}(r,t)$, giving~\cite{sekimoto1993motion}
\begin{equation} \label{lowalphayieldsurf}
    Y= \max\left\{0, \, \mathscr{h}-\frac{B}{\abs{(B+\cos t) \dfrac{\partial \mathscr{h}}{\partial r} - \dfrac{1}{Bo}\dfrac{\partial}{\partial r} \left[\dfrac{1}{r}\dfrac{\partial}{\partial r}\left(r \dfrac{\partial \mathscr{h}}{\partial r}\right)\right]}} \right\}.
\end{equation}
Similarly to the flow considered by Hinton \emph{et al.}~\cite{hinton2023stokes2}, momentum propagates instantaneously in the $\alpha \ll 1$ limit, and the material is thus immediately yielded upon commencement of oscillation. The velocity field may then be calculated by partitioning the flow domain and momentum equation (\ref{momentumFinal}) into its constituent yielded state below $Y$ and pseudo-rigid state above $Y$:
\begin{equation} \label{momentumlowalpha}
    \begin{aligned}
    0&=-(B+\cos t) \frac{\partial \mathscr{h}}{\partial r} + \frac{1}{Bo}\frac{\partial}{\partial r} \left[\frac{1}{r}\frac{\partial}{\partial r}\left(r \frac{\partial \mathscr{h}}{\partial r}\right)\right]+\frac{1+\beta}{\alpha}\frac{\partial^2 u}{\partial \zeta^2} \ \ 
    & \quad \text{for} \ \ \zeta < Y&, \\
    0&=\frac{\partial   u}{\partial \zeta} & \quad \text{for} \ \ \zeta \geq Y&.
    \end{aligned}
\end{equation}
Integrating and enforcing continuity of the velocity across the yield surface furnishes
\begin{equation} \label{velocitylowalpha}
\begin{aligned}    
    u&=\frac{\alpha}{1+\beta}\left(\frac{\zeta^2}{2} - Y \zeta\right) \left\{ (B+\cos t) \frac{\partial \mathscr{h}}{\partial r} - \frac{1}{Bo}\frac{\partial}{\partial r} \left[\frac{1}{r}\frac{\partial}{\partial r}\left(r \frac{\partial \mathscr{h}}{\partial r}\right)\right]\right\} & \quad \text{for} \quad \zeta<Y&, \\
    u&=-\frac{ \alpha Y^2}{2(1 + \beta)}\left\{ (B+\cos t) \frac{\partial \mathscr{h}}{\partial r} - \frac{1}{Bo}\frac{\partial}{\partial r} \left[\frac{1}{r}\frac{\partial}{\partial r}\left(r \frac{\partial \mathscr{h}}{\partial r}\right)\right]\right\} & \quad \text{for} \quad \zeta \geq Y&.
\end{aligned}
\end{equation}
In the limit $B \rightarrow 0$, the entire droplet is yielded and $Y \rightarrow \mathscr{h}$. The parabolic thin-film Newtonian flow profile is recovered in this limit. When $Y \rightarrow 0$, the entire layer is pseudo-plugged and the flow is brought to a halt. 

Equation (\ref{velocitylowalpha}) may be substituted into the kinematic equation (\ref{massconsFinal}) to determine the evolution of the free surface
\begin{equation} \label{lowalphaheight}
    \frac{\partial \mathscr{h}}{\partial t} = \frac{Re}{r} \frac{\partial}{\partial r} \left[r\left(\frac{\mathscr{h} Y^2}{2} - \frac{Y^3}{6}\right)\left\{ (B+\cos t) \frac{\partial \mathscr{h}}{\partial r} - \frac{1}{Bo}\frac{\partial}{\partial r} \left[\frac{1}{r}\frac{\partial}{\partial r}\left(r \frac{\partial \mathscr{h}}{\partial r}\right)\right]\right\}\right].
\end{equation}
Equation (\ref{lowalphaheight}) is a simplification of the viscoplastic governing equation reported by Garg~\cite{garg2022fluidisation}, up to choice in dimensionless groups. This equation is also identical to the evolution equation of Jalaal \emph{et al.}~\cite{jalaal2021spreading} for a thin viscoplastic droplet, under a modified gravity $g \mapsto g+ W_0 \Omega \cos{(\Omega t)}$.

\section{Numerical results for the low frequency regime} \label{sectnumerical}

In this section we present numerical results and highlight physical flow features for a region of the $(Re, B, Bo)$ parameter space in which $Bo$ is large and $Re$ is relatively small. 

\subsection{Numerical details}

The initial condition is taken to be the solution to (\ref{initialheightdimensionless}) emplaced atop the thin film; the exact numerical method for obtaining this is discussed in \S\ref{sectarrested}. 
The effects of the film thickness will not form a major point of discussion within this paper, and the simulations forthcoming are run with $\mathscr{h}_p=0.02$; no marked changes in physical behaviour are observed by varying the thickness between $0.01$ and $0.04$.

\begin{figure} 
\centering
    \includegraphics[width=15.5cm]{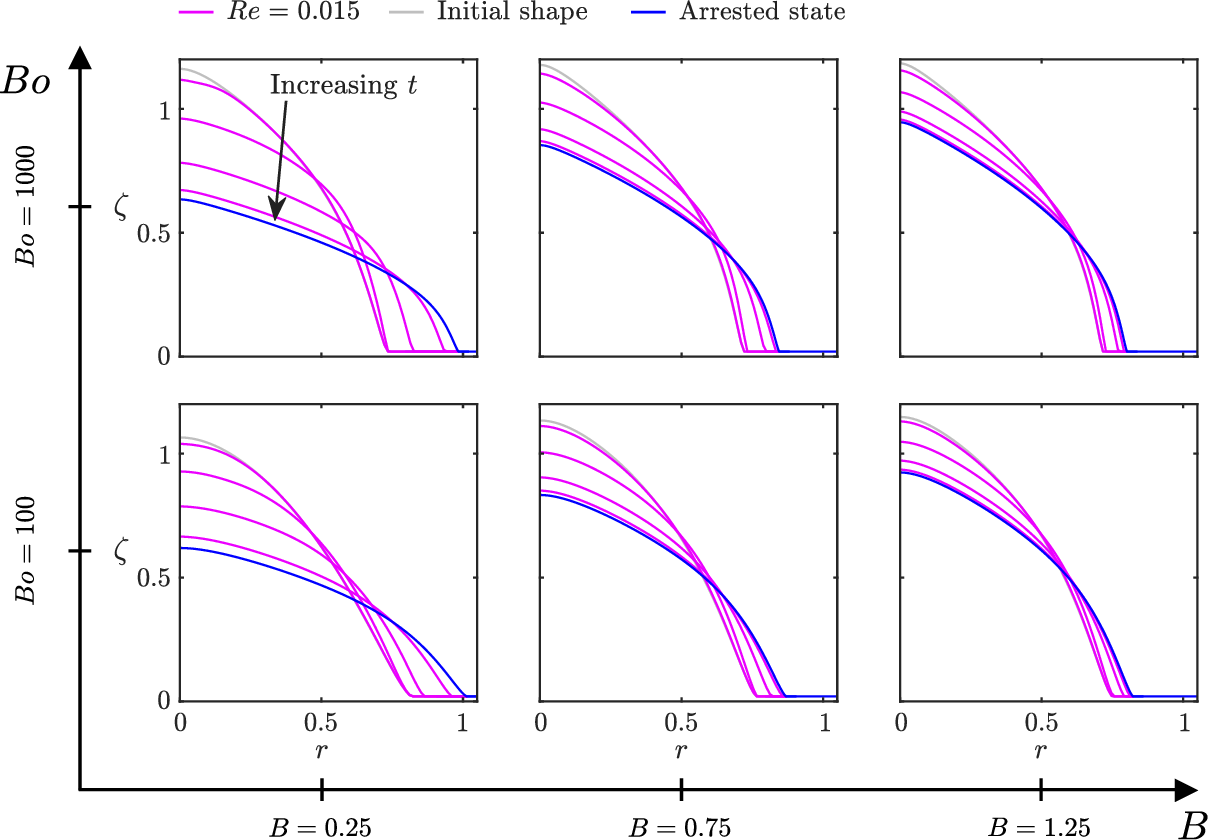}
    \caption{The free-surface profile at $t=(1-1/4)\pi, (19-1/4)\pi, (199-1/4)\pi, (1999-1/4)\pi$ for six pairs of $(B, Bo)$, $\mathscr{h}_p=0.02$ and $Re=0.015$. The magenta lines are the numerical solution to (\ref{lowalphaheight}). The droplet slumps downwards from $\mathscr{h}_0{(r)}$ (grey curve), defined in (\ref{initialheightdimensionless}), towards the arrested state $\mathscr{h}_{\infty}{(r)}$ (in blue; the solution is detailed in \S\ref{sectarrested}). The initial and final shapes are calculated using $\mathscr{h}_p=0$; little discrepancy is expected, as discussed in \S\ref{subsectcalculationofarrestedstate}.}
    \label{9figsRe0015}
\end{figure}

\begin{figure} 
\centering
    \includegraphics[width=15.5cm]{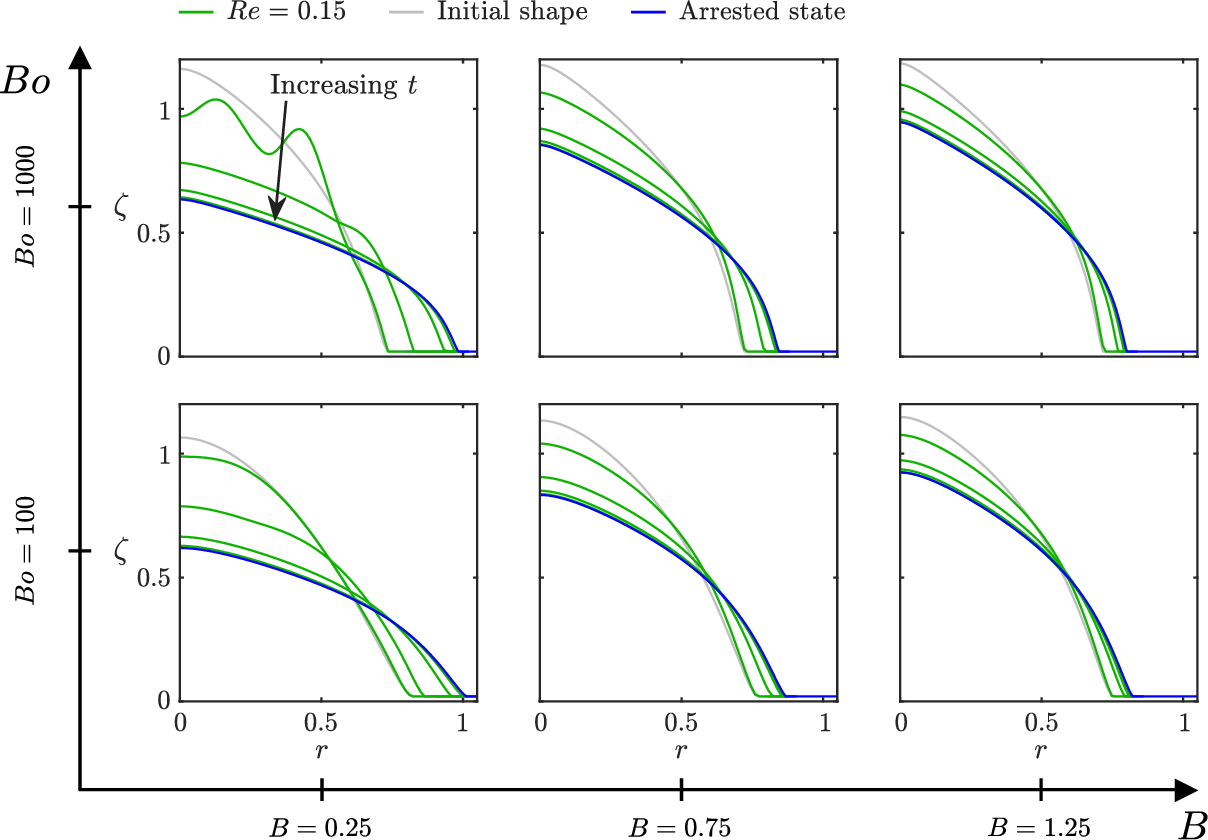}
    \caption{The free-surface profile at $t=(1-1/4)\pi, (19-1/4)\pi, (199-1/4)\pi, (1999-1/4)\pi$ for six pairs of $(B, Bo)$, $\mathscr{h}_p=0.02$ and $Re=0.15$. The green lines are the numerical solution to (\ref{lowalphaheight}). The droplet slumps downwards from $\mathscr{h}_0{(r)}$ (grey curve), defined in (\ref{initialheightdimensionless}), towards the arrested state $\mathscr{h}_{\infty}{(r)}$ (in blue; the solution is detailed in \S\ref{sectarrested}). The initial and final shapes are calculated using $\mathscr{h}_p=0$; little discrepancy is expected, as discussed in \S\ref{subsectcalculationofarrestedstate}. Free-surface waves are evident when $B=0.25$ and $Bo=1000$. The $B=1.25$ profiles at $(1999-1/4)\pi$ are virtually indistinguishable from the arrested state, but do remain slightly above it.}
    \label{9figsRe015}
\end{figure}

The evolution equation (\ref{lowalphaheight}) is integrated numerically using the method of lines; a centred finite-volume discretisation for the flux is employed in space, and a fourth-order Runge-Kutta method is utilised to integrate forwards in time. This simple explicit formulation is restricted by the requirement that the time step $\Delta t \propto \min{\left\{Re \Delta r^2, Re \Delta r^4/Bo \right\}}$, where $\Delta r$ is the spatial step, in order to satisfy the Courant–Friedrichs–Lewy condition. The resulting numerical error is $\mathcal{O}{(\Delta r^2)}$. Results for the evolution of the free-surface profile are presented in Fig. \ref{9figsRe0015} for $Re=0.015$ and Fig. \ref{9figsRe015} for $Re=0.15$, captured at $t=(1-1/4)\pi, (19-1/4)\pi, (199-1/4)\pi, (1999-1/4)\pi$ for $(B, Bo) \in \{0.25, 0.75, 1.25\}\times \{100, 1000\}$.
The profiles in Figs. \ref{9figsRe0015} and \ref{9figsRe015} are integrated using $151$ spatial grid points, which is sufficient to ensure no features are lost, while also permitting simulation to late times -- in spite of the restrictive Courant–Friedrichs–Lewy condition.

\subsection{Free-surface waves} \label{ssectWaves}

Free-surface waves are evident in Fig. \ref{9figsRe015} for $Bo=1000$ when $B=0.25$ and $Re=0.15$. The temporal snapshots in Figs. \ref{9figsRe0015} and \ref{9figsRe015} are chosen to ensure that the free surface is captured while the plate is accelerating downwards; the waves occur when the effective gravity reverses, i.e., $B+\cos{t}<0$. Thus, $B<1$ is a necessary condition to allow for the emergence of these transient instabilities (this corresponds to the maximal plate acceleration exceeding gravitational acceleration). Higher wavenumber modes are damped by the presence of surface tension. It is evident from Fig. \ref{9figsRe015} that the free-surface waves diminish in amplitude and wavenumber as the droplet slumps towards its arrested state -- the first downwards phase instigates the most severe wave pattern.

\begin{figure} 
\centering
    \includegraphics[width=12cm]{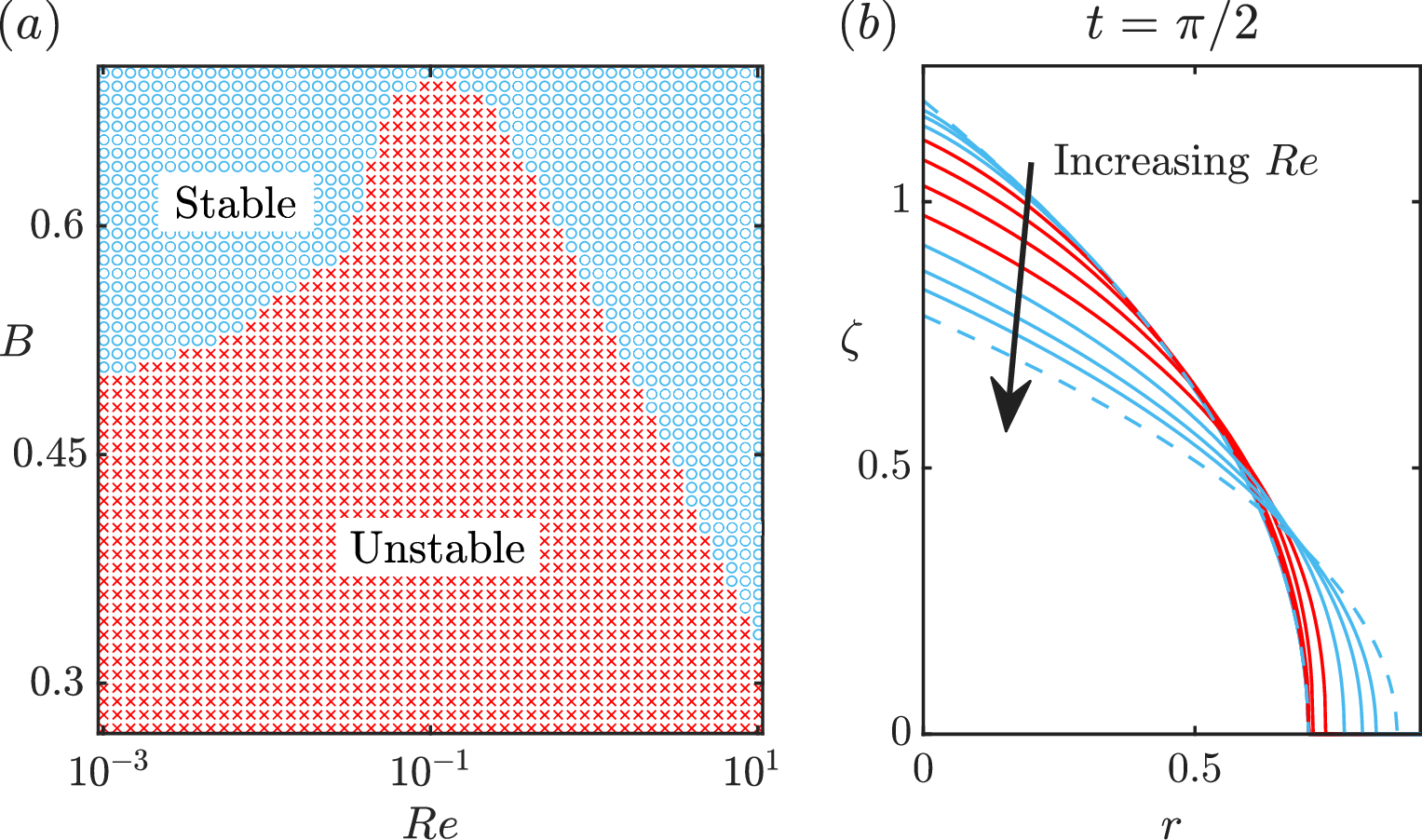}
    \caption{(a) Region of no yielding (and thus stability) in the $(Re,B)$ plane for $Bo \rightarrow \infty$ and $\mathscr{h}_p=0$; blue circles are stable, red crosses can go unstable. Instability is determined by observing whether any yielded region appears while $B+\cos{t}<0$ is satisfied. (b) The free surface at $t=\pi/2$ for $B=0.55$ and ten logarithmically spaced $Re$ values between $0.001$ and $10$. 
    The dashed blue lines are the profiles $Re \rightarrow 0$ (the initial shape $\mathscr{h}_0$) and $Re \rightarrow \infty$ (the final shape $\mathscr{h}_{\infty}$). The red curves become unstable while the blue curves do not.}
    \label{figUnstable}
\end{figure}

Although the criterion $B<1$ permits the onset of free-surface waves, the droplet may remain completely arrested during the entire downwards phase (see Fig. \ref{figseaweed} for $B=0.75$, for example) and in this case no instability will occur. Even in the $Bo \rightarrow \infty$ limit where one might expect that all wavelengths are unstable for $\cos{t}<-B$, the plasticity may entirely suppress yielding and thus forego the onset of instability -- see Frigaard \emph{et al.}~\cite{frigaard2019onset} for a discussion of this phenomenon in the case of a horizontal free surface. Therefore, $Y>0$ during downwards acceleration is necessary for the onset of free-surface waves. We present the minimal region of stability, i.e., in the $Bo \rightarrow \infty$ limit, across the $(Re,B)$ parameter space in Fig. \ref{figUnstable}a. Any finite $Bo$ will suppress the growth of high wavenumber waves, resulting in a smaller region of instability. 

Whether the droplet yields in the first downwards phase is determined by the profile that $\mathscr{h}$ adopts following the initial upward-acceleration phase $t<\pi/2$. In this way, $Re$ modulates the mode selection by determining the shape that the free surface reaches by $t=\pi/2$. 

As $Re \rightarrow 0$, the stability border appears to asymptote towards $B=1/2$. This border can be understood by noting that as $Re\to0$, the free surface evolves asymptotically slowly, so both $\mathscr{h}\approx\mathscr{h}_0$ and $\diff \mathscr{h}/\diff r\approx-1/\mathscr{h}_0$ in the first upward phase. The two conditions $Y>0$ and $B+\cos{t}<0$, which are necessary for instability, become
\begin{equation} \label{eq:h0instab}
    \mathscr{h}_0-\frac{B \mathscr{h}_0}{\abs{B+\cos{t}}} >0
\end{equation}
during downwards acceleration to observe free-surface waves. The stability boundary is given by choosing $t=\pi$ for which \eqref{eq:h0instab} becomes $B<1/2$. The non-monotonicity of the stability border as $Re$ increases is discussed further in \S\ref{subsectslumping}.

\subsection{Slumping features} \label{subsectslumping}
Similarly to the horizontally-oscillated case of Walker \emph{et al.}~\cite{walker2026viscoplastic}, a distinction between the early-time re-shaping regime, an intermediate spreading regime, and a late-time relaxation regime are evident (see Figs. \ref{9figsRe0015} and \ref{9figsRe015}). At early times $t \leq \mathcal{O}{(1/Re)}$, the apparent contact line $r_f$ is only weakly advanced while the free surface steepens in its vicinity (see Fig. \ref{9figsRe0015} for $t=(1-1/4)\pi$, $(19-1/4)\pi$ and Fig. \ref{9figsRe015} for $t=(1-1/4)\pi$). When $t \geq \mathcal{O}{(1/Re)}$, the contact line advances at the same rate as the free-surface deformation. At late times, when the droplet is close to its arrested shape, little variation in the free surface occurs during a period of oscillation. 
When overlaid, the $Re=0.015$ profiles for $t=(199-1/4)\pi, (1999-1/4)\pi$ (Fig. \ref{9figsRe0015}) are indistinguishable from the $Re=0.15$ profiles for $t=(19-1/4)\pi, (199-1/4)\pi$ (Fig. \ref{9figsRe015}). This is because the slumping behaviour for a fixed $B$ and $Bo$ attracts onto the same late-time trajectories in the effective time $Re \,t$; see also \S\ref{ssectarrestedapproach}. 

These distinct regimes provide insight into the non-monotonic stability boundary in Fig. \ref{figUnstable}a. As $Re$ increases, $\mathscr{h}$ advances into the re-shaping regime more quickly, and so steepens more severely near the apparent contact line during the initial upward phase $t<\pi/2$. Thus, the hydrostatic pressure gradients are large there at the commencement of the downwards-phase, and the droplet may yield about the contact line. 
At higher values of $Re$, the droplet spreads towards the vicinity of the arrested state rapidly during the initial upward phase, and can begin to approach the `late-time' regime. In this case, the slump may only yield during the upwards phase and not at all during the downwards phase, so the free-surface instability is entirely suppressed; see \S\ref{subsectcalculationofarrestedstate}. Free-surface profiles at $t=\pi/2$ are presented in Fig. \ref{figUnstable}b to instantiate the kinds of shapes that become unstable.

\begin{figure} 
\centering
    \includegraphics[width=15.5cm]{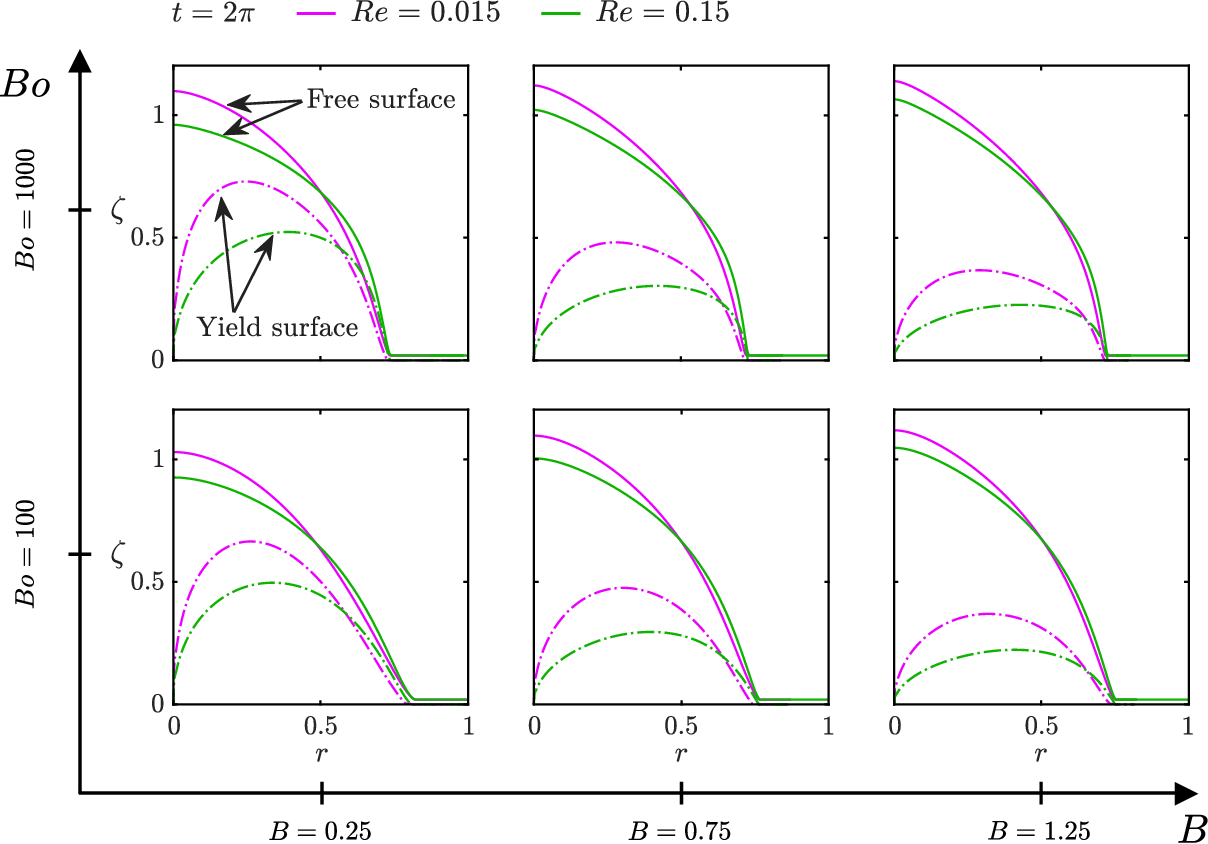}
    \caption{The yield surfaces (dot-dash lines; see (\ref{lowalphayieldsurf})) plotted beneath the free-surface profile (solid lines) when $t=2\pi$ for six pairs of $(B, Bo)$, $\mathscr{h}_p=0.02$. The green lines are the numerical solution for $Re=0.15$, while the magenta lines are the numerical solution for $Re=0.015$.}
    \label{figbubbles}
\end{figure}

\begin{figure}
\centering
    \includegraphics[width=15.5cm]{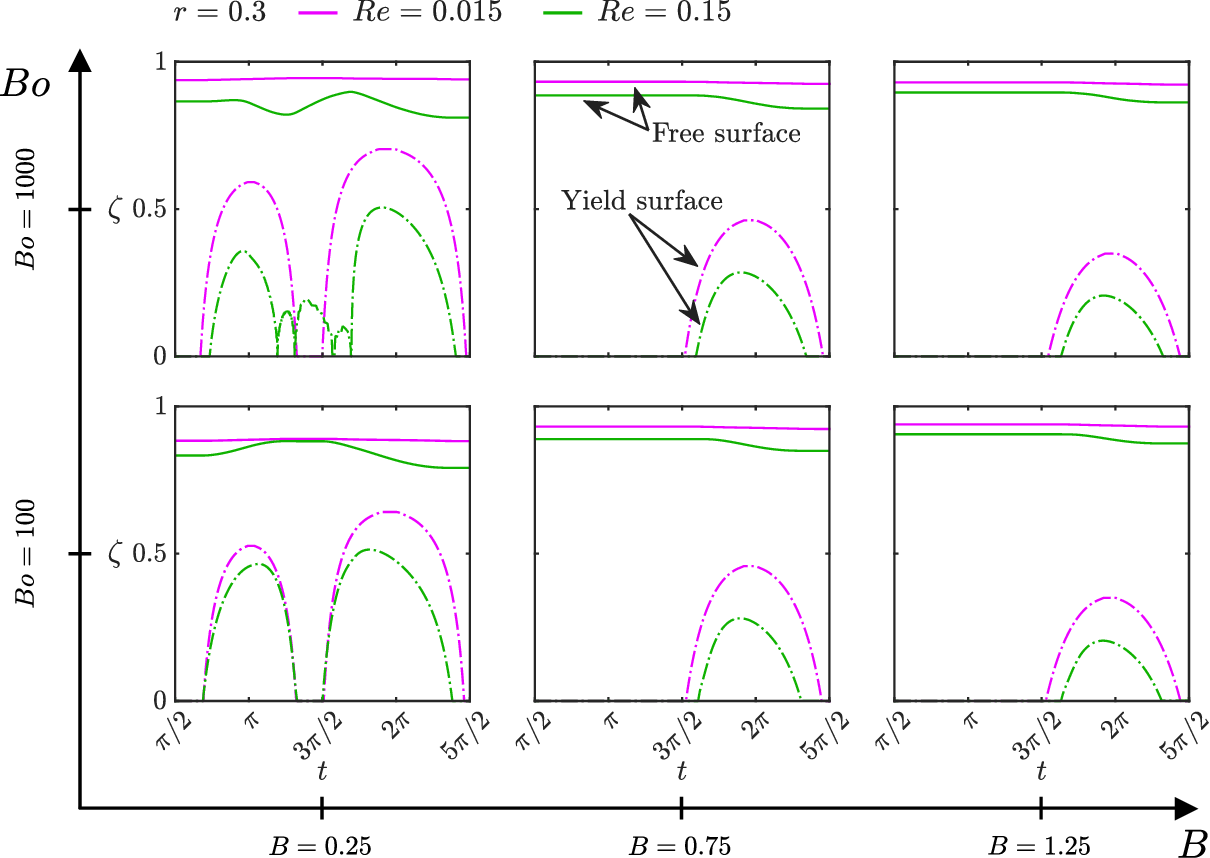}
    \caption{The yield surfaces (dot-dash lines) and free surfaces (solid lines) for $\pi/2\leq t \leq 5\pi/2$ at $r=0.3$ for six pairs of $(B, Bo)$, $\mathscr{h}_p=0.02$. The green lines are the numerical solutions for $Re=0.15$, while the magenta lines are the numerical solutions for $Re=0.015$. 
    The intricate yielding behaviour when $B=0.25$ and $Re=0.15$ is indicative of high-wavenumber free-surface wave formation; see Fig. \ref{9figsRe015}.}
    \label{figseaweed}
\end{figure}

The free-surface profiles and corresponding yield surfaces after one full period of oscillation are presented in Fig. \ref{figbubbles}. 
Capillary forces are evident in the free-surface shape at the contact point with the thin film. 
For larger values of $Re$, the free-surface height decreases more rapidly, which also reduces the yield-surface height (see equation (\ref{lowalphayieldsurf})). 
The height of the yield surfaces and the free surface at $r=0.3$ during an early period of oscillation are presented in Fig. \ref{figseaweed}.
For the $B=1.25$ case, corresponding to weaker forcing, $\mathscr{h}$ remains close to $\mathscr{h}_0{(r)}$ and the yield surface is confined to a thin region above the plate. 

When $B<1$ the deposit can yield about the time of maximum downwards acceleration $t=\pi$ (see Fig. \ref{figseaweed} for $B=0.25$), but due to the combination of plastic and capillary forces it may not (see Fig. \ref{figseaweed} for $B=0.75$ and Fig. \ref{figUnstable}). The difference in yield surface behaviour between high-wavenumber ($Bo=1000$) and low-wavenumber ($Bo=100$) free-surface waves can be observed in Fig. \ref{figseaweed} for $B=0.25$. When $B \ll 1$ the yield surface periodically approaches the free surface at sufficiently early times; far from the contact line $Y=\mathscr{h}-\mathcal{O}{(B)}$, except at times that satisfy $\abs{\cos{t}}=\mathcal{O}{(B)}$. This approach can be observed in Fig. \ref{figseaweed} when $B=0.25$.

\section{The arrested state} \label{sectarrested}
Figs. \ref{9figsRe0015} and \ref{9figsRe015} indicate the existence of an arrested profile that the droplet slumps towards. We analyse this profile and the approach to it in this section.

\subsection{Criterion for the arrested state}
When the material is rigid everywhere throughout a period of oscillation, it moves as a rigid body in step with the vibrating plate. Differentiating the momentum equation (\ref{momentumFinal}) with respect to $\zeta$ reveals that the shear stress is linear in $\zeta$ throughout an entirely rigid deposit,
\begin{equation}
    \frac{\partial ^2 \tau_{R}}{\partial \zeta^2}=0,
\end{equation}
where $\tau_{R}$ denotes the shear stress in the rigid material. Integrating this equation with respect to $\zeta$ and applying the boundary conditions (\ref{BCs}) then gives the expression for the shear stress within a rigid layer of thickness $\mathscr{h}$,
\begin{equation} \label{rigidstress}
    \tau_{ R}=\left(\zeta-\mathscr{h}\right)\left\{ (B+\cos t) \frac{\partial \mathscr{h}}{\partial r} - \frac{1}{Bo}\frac{\partial}{\partial r} \left[\frac{1}{r}\frac{\partial}{\partial r}\left(r \frac{\partial \mathscr{h}}{\partial r}\right)\right]\right\}.
\end{equation}
The rigid shear stress $\tau_{R}$ takes on its maximum magnitude at the plate $\zeta=0$. For an arrested region to occur within the droplet, the magnitude of the basal rigid stress $\abs{\tau_R}_{\zeta=0}$ must remain smaller than the yield stress, which provides the criterion for arrest
\begin{equation} \label{yieldcriterion}
    B \geq \mathscr{h} \, \abs{ (B+\cos t) \frac{\partial \mathscr{h}}{\partial r} - \frac{1}{Bo}\frac{\partial}{\partial r} \left[\frac{1}{r}\frac{\partial}{\partial r}\left(r \frac{\partial \mathscr{h}}{\partial r}\right)\right]}.
\end{equation}
If this condition holds throughout an entire oscillation and across the entire deposit, then the deposit has reached its arrested state. By substituting the initial condition at $t=0$ into the yield criterion (\ref{yieldcriterion}), it is straightforward to show that the droplet yields everywhere initially, which is a consequence of the choice of initial shape.

\subsection{Calculation of the arrested state} \label{subsectcalculationofarrestedstate}
The magnitude of the basal stress \eqref{rigidstress} attains its maxima when $\cos t = 1$, i.e., at $t= 2 n \pi$, where $n$ is a non-negative integer. Enforcing that the maximum basal stress is never above the yield stress provides a criterion for a fully rigid profile
\begin{equation} \label{rigidcriterion}
    B \geq \mathscr{h}\, \abs{(B+1) \frac{\partial \mathscr{h}}{\partial r} - \frac{1}{Bo}\frac{\partial}{\partial r} \left[\frac{1}{r}\frac{\partial}{\partial r}\left(r \frac{\partial \mathscr{h}}{\partial r}\right)\right]}.
\end{equation}
Any profile which satisfies (\ref{rigidcriterion}) is a fully rigid state. When $\alpha$ is small and the initial shape starts `above' the rigid state -- as is the set-up in this paper -- a unique arrested state is approached which we denote $\mathscr{h}_{\infty} {(r)}$. This final state is defined by equality of (\ref{rigidcriterion})
\begin{equation} \label{finalshapeEQ}
    B = \mathscr{h}_{\infty} \abs{-(B+1) \frac{\diff \mathscr{h}_{\infty}}{\diff r} + \frac{1}{Bo}\frac{\diff}{\diff r} \left[\frac{1}{r}\frac{\diff}{\diff r}\left(r \frac{\diff \mathscr{h}_{\infty}}{\diff r}\right)\right]}.
\end{equation}
This shape is indeed equivalent to a droplet slumped to arrest on a stationary plate due to a modified gravity $g \mapsto g+W_0 \Omega$. 
This equivalence occurs because the shear stress within a rigid droplet under such additional hydrostatic forcing (on a stationary plate) takes the exact form of the maximum rigid stress per period of the oscillatory problem. The two configurations differ in the rate at which they approach this arrested state, however, which will be explored in \S\ref{ssectarrestedapproach}. 

The arrested state is found to be dependent on only a single dimensionless parameter and re-scaled thin film height $\bar{\mathscr{h}}_p$. We define the re-scaled free surface height $\bar{\mathscr{h}}$ and radius $\bar{r}$ as
\begin{equation}
    \mathscr{h}_{\infty}=\left(\frac{B}{B+1}\right)^{2/5} \bar{\mathscr{h}}, \ \ \mathscr{h}_p=\left(\frac{B}{B+1}\right)^{2/5} \bar{\mathscr{h}}_p, \ \ r=\left(\frac{B+1}{B}\right)^{1/5} \bar{r},
\end{equation}
a transformation under which equation (\ref{finalshapeEQ}) maps to
\begin{equation} \label{eq:finalshape}
    1 = \bar{\mathscr{h}} \abs{-\frac{\diff \bar{\mathscr{h}}}{\diff \bar{r}} + \mathcal{S}\frac{\diff}{\diff \bar{r}} \left[\frac{1}{\bar{r}}\frac{\diff}{\diff \bar{r}}\left(\bar{r} \frac{\diff \bar{\mathscr{h}}}{\diff \bar{r}}\right)\right]}.
\end{equation}
with the capillary strength parameter $\mathcal{S}$ defined as
\begin{equation}
    \mathcal{S}=\frac{B^{2/5}}{Bo \left(B+1\right)^{7/5}},
\end{equation}
which is proportional to the ratio of gravitational acceleration to the maximal acceleration experience by the droplet. It should be noted that $\mathcal{S}$ is small for $B\ll1$ and for $B\gg1$ but can be significant at intermediate values of $B$. 

The three boundary conditions and integral constraint (in the limit of $\bar{\mathscr{h}}_p\to0$), are
\begin{equation} \label{eq:FSBCS}
    \frac{\diff\bar{\mathscr{h}}}{\diff \bar{r}}(0)=0, \ \ \bar{\mathscr{h}}(\bar{r}_{f\infty})=0, \ \ \frac{\diff \bar{\mathscr{h}}}{\diff \bar{r}}(\bar{r}_{f\infty})=0, \ \ 2 \pi \int_0^{\bar{r}_{f \infty}} \bar{\mathscr{h}} \bar{r}\diff \bar{r}=1.
\end{equation}
The profile $\bar{\mathscr{h}}$ is monotonic in $\bar{r}$ in this limit, and the absolute value may be removed from (\ref{eq:finalshape}). Numerical integration is required to solve (\ref{eq:finalshape}, \ref{eq:FSBCS}). Using MATLAB's built-in boundary value problem solver `bvp4c', we begin with an initial guess for $\bar{r}_{f \infty}$ and solve for $\bar{\mathscr{h}}$ subject to the three boundary conditions. The volume of the deposit is then calculated. The guess for $\bar{r}_{f \infty}$ is adjusted until the volume is within $1\pm10^{-6}$, akin to a shooting method. This is a simpler scheme than that employed by Jalaal \emph{et al.}~\cite{jalaal2021spreading}, as we are not considering the complications at the contact line associated with the thin film. Also, to account for the singular behaviour of (\ref{eq:finalshape}) at $\bar{r}=0$ and $\bar{\mathscr{h}}=0$, a small regularisation in the radial coordinate is introduced at these two points, which we denote as $\nu$. The boundary conditions we actually solve for are $\bar{\mathscr{h}}'(\nu)=0$, $\bar{\mathscr{h}}(\bar{r}_{f\infty}-\nu)=\sqrt{8/3 \mathcal{S}} \nu^{3/2}$, $\bar{\mathscr{h}}'(\bar{r}_{f\infty}-\nu)=-\sqrt{6/\mathcal{S}}\nu^{1/2}$. We choose $\nu=10^{-6}$, which is sufficiently small to ensure that the solution is insensitive to any further reduction. 

\begin{figure*}
\centering
    \includegraphics[width=8cm]{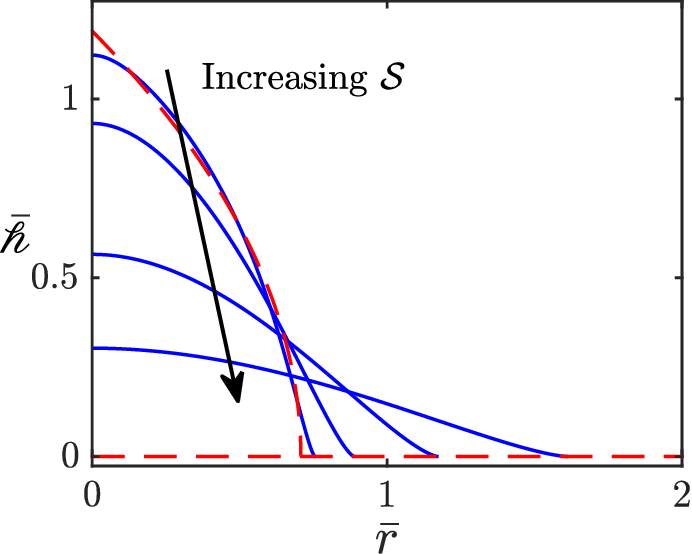}
    \caption{The arrested profiles for $\mathcal{S}=0.01, 0.1, 1, 10$, the numerical solution to (\ref{eq:finalshape}) with respect to (\ref{eq:FSBCS}), are in solid blue. The limiting cases of $\mathcal{S}=0$ and $\mathcal{S} \rightarrow \infty$ are the dashed red lines.}
    \label{fig:FS}
\end{figure*}

The resultant final shape (for $\bar{\mathscr{h}}_p=0$) is plotted in Fig. \ref{fig:FS} for a few values of $\mathcal{S}$, including the limiting cases of $\mathcal{S}=0$ and $\mathcal{S} \rightarrow \infty$.
In the $\mathcal{S}\rightarrow 0$ limit, where surface tension is ignored, the free-surface profile is
\begin{equation} \label{FSgravityonly}
    \mathscr{h}_{\infty}=\sqrt{\frac{2 B}{B+1}\left(r_{f \infty}-r\right)}, \quad r_{f\infty}=\left[\frac{225 \left(B+1\right)}{128 \pi^2 B}\right]^{1/5},
\end{equation}
which is indeed identical to the entirely gravity-driven arrested state (\ref{diminitialheight}) under a modified gravity $g \mapsto g+W_0 \Omega$. The arrested state is also plotted in Figs. \ref{9figsRe0015} and \ref{9figsRe015}, and is appropriately slumped towards.

When $\mathcal{S}\ll 1$, boundary layers appear about $r=0$ and $r=r_{f \infty}$ to satisfy the boundary conditions on the free-surface gradients there, both of identical thickness: $\bar{r}=\mathcal{O}{\left(\sqrt{\mathcal{S}}\right)}$ and $\bar{r}_{f \infty}-\bar{r}=\mathcal{O}{\left(\sqrt{\mathcal{S}}\right)}$. As $\mathcal{S}$ increases and capillary effects are more prominent, the curvature decreases and the droplet smears out to a larger footprint. As $\mathcal{S}\rightarrow \infty$, the shape approaches an entirely flat profile, where the final contact line scales as $\bar{r}_{f \infty}\sim \mathcal{S}^{1/7}$ and $\bar{\mathscr{h}} \sim \mathcal{S}^{-2/7}$~\cite{jalaal2021spreading}.

\subsection{Approach to the arrested state} \label{ssectarrestedapproach}

In this sub-section, the approach to the arrested state is investigated. The analysis in this section remains valid irrespective of the thickness of the basal film.

\begin{figure} 
\centering
    \includegraphics[width=7cm]{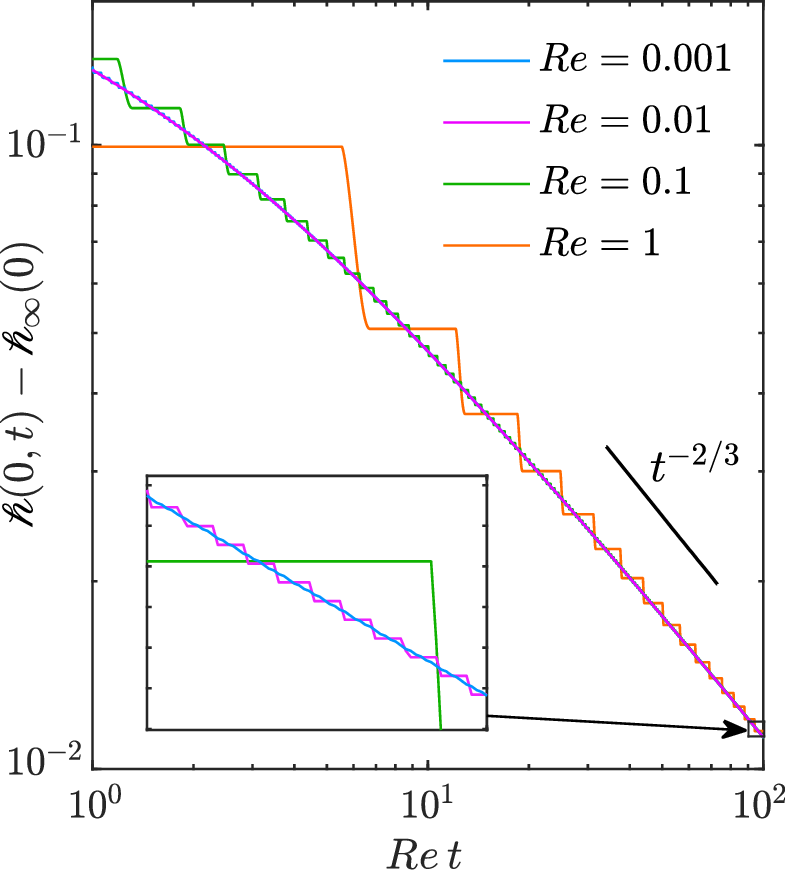}
    \caption{The temporal decay of height perturbations at $r=0$ for late times, plotted against the effective time $Re \, t$ with $B=1$, $Bo\rightarrow \infty$, $\mathscr{h}_p=0$. Oscillations about the mean decay are evident. The curves correspond to $Re=0.001, 0.01, 0.1, 1$. All trajectories approach the arrested state with decay rate $t^{-2/3}$.}
    \label{fig:tminustwothirds}
\end{figure}

We write $\mathscr{h}{(r,t)}=\mathscr{h}_{\infty}{(r)} + \tilde{\mathscr{h}}{(r,t)}$, where $\tilde{\mathscr{h}}{(r,t)}$ represents the difference between the slumped deposit at a large finite time and the arrested state $\mathscr{h}_{\infty}{(r)}$. The droplet must only yield for short time periods around the times of maximum basal stress $\cos t= 1$, i.e., at the top of its oscillation cycle. It is rigid throughout the remaining period. This yielding window is $t \in [2n\pi-\tilde{T}_n, 2n\pi + \tilde{T}_n]$ for some small $\tilde{T}_n$ and large $n$. Substituting these expansions into the yield criterion (\ref{yieldcriterion}) and yield surface formula (\ref{lowalphayieldsurf}) reveals the late-time scalings~\cite{walker2026viscoplastic}
\begin{equation} \label{scalingT}
    \tilde{T}_n \sim \sqrt{\tilde{\mathscr{h}}}, \qquad Y \sim \tilde{\mathscr{h}}.
\end{equation}
Since the flux of material, $Q(r,t)$ is only non-vanishing during brief time intervals of duration $\tilde{T}_n$, period-averaging provides the leading-order height evolution as $\partial \mathscr{h}  /\partial t \sim -\tilde{T}_n \partial Q /\partial r$. In addition, substitution of (\ref{scalingT}) into the flux of (\ref{lowalphaheight}) gives $Q\sim Re Y^2$, and so
\begin{equation} \label{scalingH}
    \frac{\tilde{\mathscr{h}}}{t} \sim Re Y^2 \tilde{T}_n.
\end{equation}
Solving (\ref{scalingT}-\ref{scalingH}) simultaneously reveals the long-time decay of a perturbation to the arrested state
\begin{equation}
    \tilde{\mathscr{h}} \sim (Re \, t)^{-2/3}.
\end{equation}
This decay does not depend on $B$ or $Bo$, which instead determine the spatial structure of the late-time perturbation, which decomposes as $\mathscr{h}-\mathscr{h}_{\infty}=(Re \, t)^{-2/3} F{(r; B, Bo)}$~\cite{hogg2009slumps, walker2026viscoplastic}. Thus, for a fixed $B$ and $Bo$, we expect the late-time profiles to collapse onto the same trajectory in the `effective time' $Re \, t$. This trajectory is illustrated in Fig. \ref{fig:tminustwothirds} for $B=1$, $\mathscr{h}_p=0$ and $Bo \rightarrow \infty$.

Executing a similar argument for Herschel-Bulkley fluids~\cite{herschel1926konsistenzmessungen} provides 
\begin{equation}
    \tilde{\mathscr{h}} \sim
    \begin{cases}
    \left( {\delta \alpha t}/{\beta}\right)^{-2/3}  & N > 1 \\
    \left( \delta \alpha t\right)^{-2N/(2+N)} & N < 1
\end{cases}
\end{equation}
where $N$ is the Herschel-Bulkley index, and $\alpha$ is appropriately modified to account for the new power-law behaviour above yield (see Appendix \ref{app:HBindex}). At late times, when $N>1$, the viscosity contribution from the Newtonian solvent dominates the momentum equation (\ref{momentumFinal}), while when $N<1$ the elastic shear stress dominates. In the singular limit where there is no solvent ($\beta = 0$), $\tilde{\mathscr{h}} \sim (Re \, t)^{-2N/(2+N)}$ regardless of $N$.

For slumping under gravity alone, Hogg \& Matson~\cite{hogg2009slumps} showed that the free-surface profile of a Bingham fluid asymptotically approaches its arrested state (\ref{diminitialheight}) as $t^{-1}$.
Although the arrested state of a droplet on a stationary plate under a modified gravity $g \mapsto g+W_0 \Omega$ is identical to the present vibrational case (\ref{finalshapeEQ}), there is a slower approach of $\mathscr{h}-\mathscr{h}_{\infty} = \mathcal{O}(t^{-2/3})$ towards the same arrested state. The vibrational droplet only yields for diminishing periods around the time of maximal plate forcing resulting in a slower approach.

\section{Discussion of previous experiments} \label{sectExperiments}
In this section we compare our thin, low $\alpha$ model to the experimental results of Garg \emph{et al.}~\cite{juel2021fluidisation}. We make some comments about the experimental regimes of validity of our model, and draw some insights about the respective roles of viscoplasticity and elasticity. The primary focus is on the chocolate experiments, although some discussion is extrapolated to the Carbopol experiments of Garg \emph{et al.}~\cite{juel2021fluidisation} and the results of the finite-aspect-ratio Saramito-Herschel-Bulkley model (Carbopol) simulations of Woodbridge \emph{et al.}~\cite{woodbridge2026spreading}.

\subsection{Summary of the experiments}

In the experiments of Garg \emph{et al.}~\cite{juel2021fluidisation}, a syringe was filled with $4.5$~mL of material, which was released slowly onto a flat thin film of the same material. The material spread across the film, reaching apparent equilibrium under gravity following deposition before the onset of vibration. The experimental apparatus required a short ramp-up time, denoted $t_{\text{ramp}}$, before reaching their maximum acceleration, at which point the plate position is oscillated with vertical position $A \sin{(2\pi ft)}$; $A=W_0/2\pi f$ is the oscillation amplitude and $f=\Omega/2\pi$ is the oscillation frequency. 
The material parameters of molten chocolate under these experimental conditions are obtained by Bergemann \emph{et al.}~\cite{bergemann2018elastic} and are presented in~\cite{juel2021fluidisation}: $\rho=1247$~kg~$\text{m}^{-3}$, $\tau_Y=36.1$~Pa, $\mu=8.7$~Pa~s and $N=1$. The chocolate experiments are run for oscillation amplitudes $7~\text{mm}\leq A \leq 11.9~\text{mm}$, and for frequencies $6~\text{Hz} \leq f \leq 9~\text{Hz}$. The basal film thickness is $h_p=1.14~\text{mm}$.

Based on the cross-sections in figure 7 of~\cite{juel2021fluidisation} and assuming axisymmetry of the deposited chocolate profiles, the deposited volume is $V=3.66$~mL (not the reported value of $V=4.5$~mL). This discrepancy is likely due to non-axisymmetry in the experiments. The volume $V=3.66$~mL is deployed in our calculation of the dimensionless groups. 
The corresponding height and length scales (\ref{HLscales}) are $H=7.96$~mm, $L=21.4$~mm. No estimate of the surface tension is provided in~\cite{juel2021fluidisation}, but a value of $\sigma=0.033$~N~$\text{m}^{-1}$ at $50^\circ$~C was reported by Keijbets~\cite{keijbets2009solid} for a similar chocolate. A weak decrease in surface tension with temperature is noted. Extrapolating linearly, we loosely estimate that the surface tension is $\sigma=0.035$~N~$\text{m}^{-1}$ at the experimental temperature of $28.2^\circ$~C. Such a choice is relatively inconsequential, as $Bo$ will still be large. We estimate the solvent viscosity for the chocolate using reported values for cocoa-butter~\cite{mazo2016effect,csekerouglu2021effects}, which is two orders of magnitude lower than the bulk viscosity reported by Garg \emph{et al.}~\cite{juel2021fluidisation}. Thus, $\beta \ll 1$ and we choose to ignore the solvent phase. 

Bergemann \emph{et al.}~\cite{bergemann2018elastic} determined that the chocolate is moderately elastic with a modulus of $G=700$~Pa before rotation commences. After a full cycle of rotation, it reaches a weakly elastic modulus of $G=44000$~Pa indicating mesoscopic re-organisation of the material during fluidisation. The exact response of the elastic modulus to stress history in the case of vertical vibration remains unclear, though Garg \emph{et al.}~\cite{juel2021fluidisation} speculate that a larger number of oscillation cycles, during which the drop is indeed only momentarily fluidised, may be required to achieve a similar increase. We discuss both the $G=700$~Pa and $G=44000$~Pa bounds further below.

The dimensionless groups for the chocolate experiments are shown in table \ref{TABLE:experiments}. The aspect ratio is given by $\varepsilon=0.371$ across all experiments.
\begin{table}
\setlength{\tabcolsep}{4pt}
\renewcommand{\arraystretch}{1.25}
    \centering
    \begin{tabular}{c c c || c c c c c c c}
    \hline
    $a$ (m/$\text{s}^2$) & $f$ (Hz) & $A$ (mm) & $B$ & $\alpha$ & $\delta$ & $Bo$ & $Wi$ (pre-fluidised) & $Wi$ (fluidised) & $\varepsilon$ \\
    \hline
    $3.88g$ & $9$ & $11.9$ & $0.258$ & $0.513$ & $0.206$ & $623$ & $0.390$ & $0.00621$ & $0.371$ \\
    $2.09g$ & $8$ & $8.1$ & $0.479$ & $0.456$ & $0.140$ & $335$ & $0.236$ & $0.00376$ & $0.371$ \\
    $1.60g$ & $7$ & $8.1$ & $0.625$ & $0.399$ & $0.140$ & $256$ & $0.207$ & $0.00328$ & $0.371$ \\
    \hline
    \end{tabular}
    \caption{Parameters from some of the experiments of \cite{juel2021fluidisation} and corresponding dimensionless groups. }
    \label{TABLE:experiments}
\end{table}
Additionally, the dimensionless size of the thin film at the base is $\mathscr{h}_p=0.143$. The pre-fluidisation Weissenberg number is obtained from $G=700$~Pa, while the fluidised Weissenberg number uses the post-fluidisation value of $G=44000$~Pa. In addition, $B=g/a$ and $\alpha$, $\delta$, $\varepsilon$ and $Wi$ are relatively small, and $Bo$ is large. Therefore, many of the low-frequency assumptions of \S\ref{subsectlowalpha} are satisfied but $\varepsilon$ is not that small. Nonetheless, qualitative comparison between the theory and the experiments is worthwhile.

\subsection{Comparison to experiments}
\begin{figure*} 
\centering
    \includegraphics[width=15.7cm]{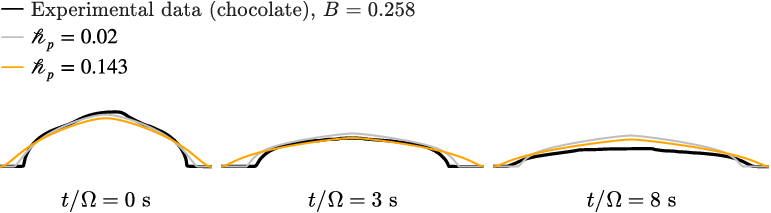}
    \caption{The evolution of the droplet profile $\mathscr{h}-\mathscr{h}_p$ for our model with $\mathscr{h}_p=0.02$ (grey) and $\mathscr{h}_p=0.143$ (gold), compared to the experimental cross-sections of Garg \emph{et al.}~\cite{juel2021fluidisation} (black); data given in top row of table \ref{TABLE:experiments}. The numerical solution for $\mathscr{h}_p=0.143$ is initiated at the $\mathscr{h}_p=0$ initial state, because it is a better initial fit to the numerical data. The cross-sections begin with a dimensional volume of $3.66$~mL, and additional loss of mass due to spreading in the in-page direction is particularly evident by $t=8/\Omega$~s.}
\label{fig:experimentalcomparisonDroplets}
\end{figure*}

The theoretical droplet profile for $B=0.258$ is plotted alongside the experimental cross-sections at $t/\Omega=0$~s, $t/\Omega=3$~s and $t/\Omega=8$~s in Fig. \ref{fig:experimentalcomparisonDroplets}.
The experimental and dimensionless parameters for these data align with the top row of table \ref{TABLE:experiments}. Numerical solutions with both $\mathscr{h}_p=0.02$ and the experimental thin-film height $\mathscr{h}_p=0.143$ are presented. The simulations for both $\mathscr{h}_p=0.02$ and $\mathscr{h}_p=0.143$ are commenced with the initial profile associated with $\mathscr{h}_p=0$, because it is a better approximation of the experimental initial shape. 
There are two possible explanations for this initial shape discrepancy. The approach to the gravitationally-driven arrested state is notoriously slow on experimental timescales~\cite{cochard2007measurements,ben2025viscoplastic}, and perhaps not enough time had passed for the droplet to properly relax towards the fully slumped shape. Another possibility is the neglecting of $\mathcal{O}{(\varepsilon)}$ plastic stresses in our model; Liu \emph{et al.}~\cite{liu2018axisymmetric} observe that the axisymmetric gravitationally-slumped arrested state is $\mathcal{O}{(\varepsilon)}$ taller than its fully shallow counterpart. The discrepancy between our model and the data is in the realm of this $\varepsilon=0.371$ magnitude.

The comparison of the model with the experimental data at later times ($t/\Omega=3$~s and $t/\Omega=8$~s in Fig. \ref{fig:experimentalcomparisonDroplets}) reveals that the experimental cross-sections appear to be losing mass -- likely due to non-axisymmetric spreading in the in-page direction.

\begin{figure} 
\centering
    \includegraphics[width=15.5cm]{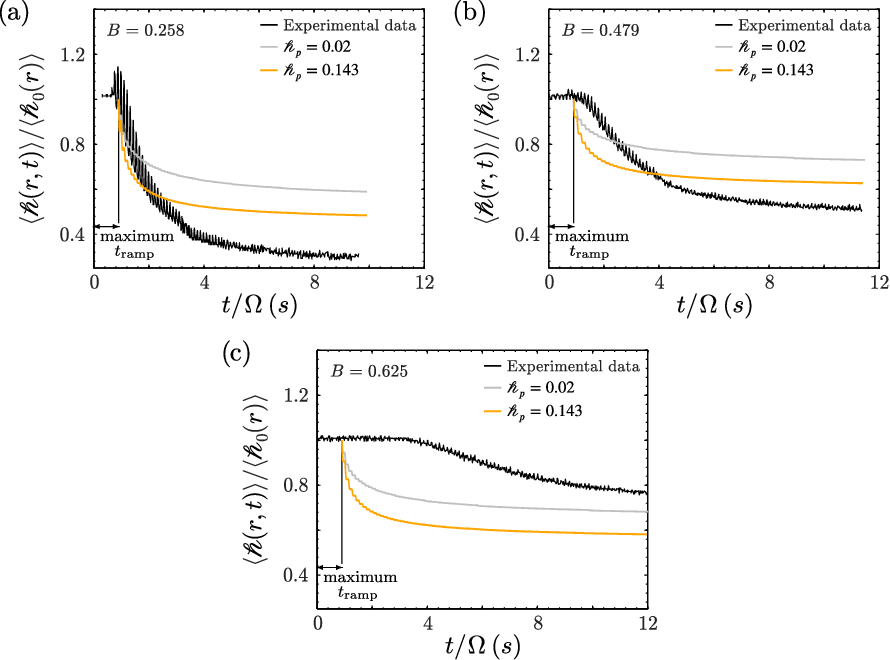}
    \caption{The evolution of the normalised central-half average $\langle \mathscr{h}(r,t)\rangle/\langle \mathscr{h}_0(r)\rangle$ of the numerical droplet free surface compared to the experiments of Garg \emph{et al.}~\cite{juel2021fluidisation}. The central-half average is defined in (\ref{averagingFormula}). The grey and gold curves correspond to different film thicknesses, $\mathscr{h}_p$. The experimental curves correspond to the dimensionless groups given in table \ref{TABLE:experiments}: (a) the $B=0.258$ curve, which is given by the same parameter values as for the droplet in Fig. \ref{fig:experimentalcomparisonDroplets}, (b) the $B=0.479$ curve, and (c) the $B=0.625$ curve.}
    \label{fig:experimentalcomparisonHeights}
\end{figure}

Fig. \ref{fig:experimentalcomparisonHeights} compares the evolution of the droplet thickness between the present theory and the experimental data for the three rows in table \ref{TABLE:experiments}. 
To compare to the experimental data, we define the central-half average of the droplet thickness as \cite{juel2021fluidisation}
\begin{equation} \label{averagingFormula}
    \langle \mathscr{h}(r,t)\rangle=\frac{2}{r_f(t)}\int_0^{r_f(t)/2} \left[ \mathscr{h}(r,t)-\mathscr{h}_p\right] \diff r,
\end{equation}
The normalised quantity $\langle \mathscr{h}(r,t)\rangle/\langle \mathscr{h}_0(r)\rangle$ is used in Fig. \ref{fig:experimentalcomparisonHeights}. In (a) and (b), the dynamics are qualitatively well-described by the viscoplastic theory, though the experiments appear to slump lower at later times. This discrepancy is most likely owing to the non-axisymmetric spreading evident in Fig. \ref{fig:experimentalcomparisonDroplets}. There is some early-time disparity between experiments and our theory evident in all three plots; in (b) and (more obviously) (a), vertical oscillations, associated with elasticity, are prevalent at early times.  
The viscoplastic model exhibits undulations about its mean slumping but these do not give rise to increases in the central-half average of the droplet thickness. The viscoelastic oscillations diminish in amplitude as the droplet slumps. 
In (c) the observed oscillations are on the scale of measurement error and so are most likely noise rather than elastic effects. The viscoplastic theory nevertheless does not resemble the observed experimental dynamics, and the onset of perceptible spreading is delayed. We discuss the source of this discrepancy below.

A disparity between our model and the experiments is the assumption that $\varepsilon\ll \delta$. The elastic memory terms of order $\mathcal{O}{(\varepsilon Wi/\delta)}$ in the constitutive law (\ref{scaledsaramito}) may not be small at early times for the chocolate (see table \ref{TABLE:experiments}). The dimensionless magnitude of these terms is given by the Deborah number
\begin{equation}
    De=\frac{\varepsilon Wi}{\delta} \equiv \frac{\mu \Omega}{G},
\end{equation}
which falls in the range $0.547\leq De \leq 0.703$ when $G=700$~Pa (pre-fluidised) for the experiments considered herein, which suggests that the elastic memory effects may be contributing to the early-time dynamics. Eventually, once the mesoscopic re-organisation period has subsided, $0.00870\leq De \leq 0.0112$ (fluidised) and the elastic memory terms can be ignored, and viscoplasticity dominates. The pre-fluidisation Deborah numbers for sub-plots (a), (b), and (c) of Fig. \ref{fig:experimentalcomparisonHeights} are $De=0.703$, $0.625$, and $0.547$ respectively. 

To provide some insights into the influence of weak elasticity on the early-time behaviour, we adapt (\ref{lowalphaheight}) to include the elastic memory terms, with $\beta\rightarrow 0$,
\begin{equation} \label{lowalphaheightDeborah}
\begin{aligned}[t]
    \frac{\partial \mathscr{h}}{\partial t} = \frac{\delta \alpha}{r} \frac{\partial}{\partial r} &\left[ 
    r\left(\frac{\mathscr{h} Y^2}{2} - \frac{Y^3}{6}\right)\left\{ (B+\cos t) \frac{\partial \mathscr{h}}{\partial r} - \frac{1}{Bo}\frac{\partial}{\partial r} \left[\frac{1}{r}\frac{\partial}{\partial r}\left(r \frac{\partial \mathscr{h}}{\partial r}\right)\right]\right\}\right. \\
    &\left. \ +\frac{De \, r \mathscr{h}^{3/2}}{3} \frac{\partial}{\partial t}\left(\mathscr{h}^{3/2}\left\{ (B+\cos t) \frac{\partial \mathscr{h}}{\partial r} - \frac{1}{Bo}\frac{\partial}{\partial r} \left[\frac{1}{r}\frac{\partial}{\partial r}\left(r \frac{\partial \mathscr{h}}{\partial r}\right)\right]\right\} \right) \right];
\end{aligned}
\end{equation}
this equation is a simplification of equation (4.50) of Garg~\cite{garg2022fluidisation}.
Full analysis of (\ref{lowalphaheightDeborah}) is beyond the scope of this paper, but it is evident that if the deformation per cycle is small (for instance, if $\delta \alpha$ is small and $De$ is not too large, as is the case in these experiments), (\ref{lowalphaheightDeborah}) may be linearised about the solution with $De=0$ to find that the elastic contribution gives a correction $\partial \mathscr{h}/\partial t \propto -\sin t$. In this regime, elasticity gives rise to oscillations about the viscoplastic slumping solution (cf. figure 4.8 of Garg~\cite{garg2022fluidisation}; larger $De$ results in significant viscoelastic oscillations but only slight suppression of spreading). This suggests that the neglected elastic memory effects may not be the primary cause of the delayed onset of slumping in Fig. \ref{fig:experimentalcomparisonHeights}c.

\begin{figure} 
\centering
    \includegraphics[width=15.5cm]{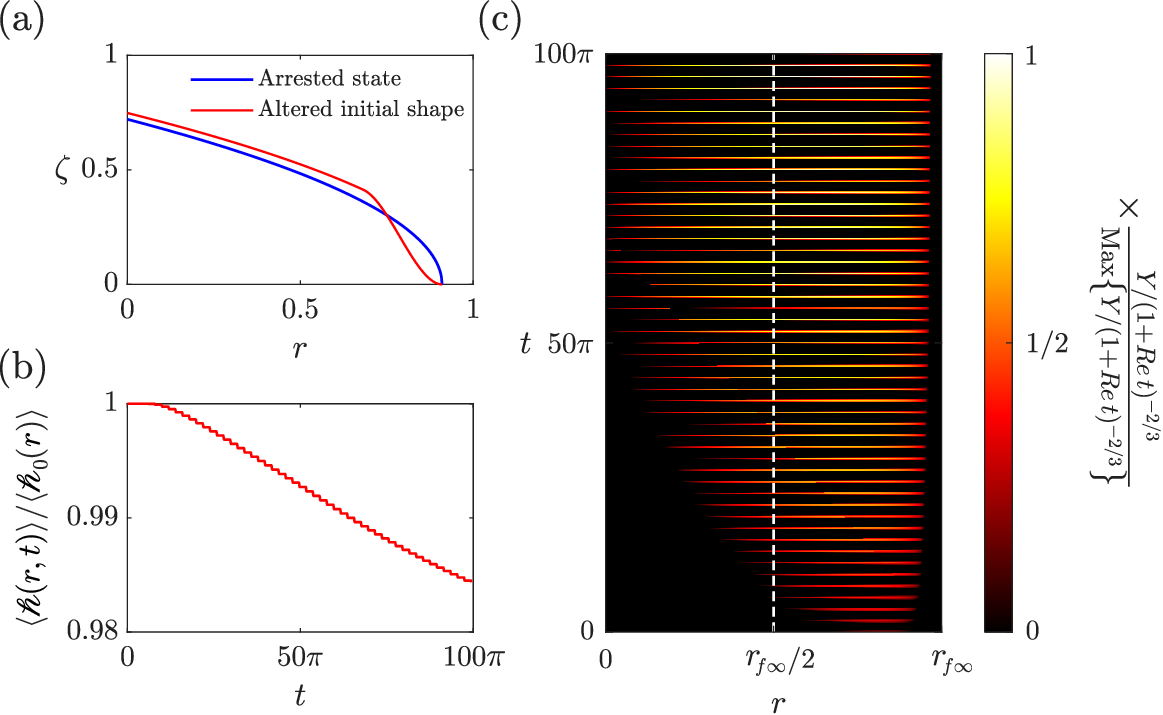}
    \caption{A different initial shape which yields only near the contact line at early times, before the yield surface creeps towards the central-half core. (a) The construction of the initial shape (red) compared to the $t\to\infty$ arrested state (blue); a cubic joins the inner core to the contact line, which is where the droplet initially yields. (b) The trajectory of the central-half average; flow in the central region is `onset' at $t\approx 18.8$. (c) The yield surface height, normalised by the late-time parameter $(1+Re\,t)^{-2/3}$, as it spreads towards the core of the droplet. The white dashed line is the centre of the averaging window $r_{f \infty}/2$; once the yield surface first crosses this threshold, slumping is observable in the central-half average (b). The simulations are run with $Bo\rightarrow\infty$, $\mathscr{h}_p=0$, $B=0.4$, $Re=0.2$.}
    \label{fig:newIC}
\end{figure}

Below, by choosing a different initial shape, we show that the delayed onset of slumping can occur under the influence of viscoplasticity and geometry alone. 
The original choice of initial condition (\ref{initialheightdimensionless}) ensures that the entire footprint of the droplet will yield at some point throughout an oscillation cycle (see Figs. \ref{figbubbles} and \S\ref{sectarrested}),  and thus a delayed onset of slumping is not possible with this initial shape. However, experimentally, the initial shapes are not perfectly gravitationally slumped solutions; a deposited profile may remain below yield wherever it initially satisfies (\ref{rigidcriterion}). In particular, an experimental initial shape could yield about the contact line at early times, while the central-half core remains unyielded. In this instance, the central-half average (\ref{averagingFormula}) will remain apparently stationary until the outer yielded region migrates inwards towards the core, which offers a mechanism to reproduce the experimental behaviour in Fig. \ref{fig:experimentalcomparisonHeights}c. To demonstrate this possibility, we construct one such initial profile; for simplicity, we consider the $Bo\rightarrow\infty$ and $\mathscr{h}_p=0$ limit. We choose a rescaled version of the $t\to\infty$ arrested state profile (\ref{FSgravityonly}) to represent the inner core $r < \mathscr{l}r_{f\infty}$. The parameter $\mathscr{l}$ chooses the proportion of the initial shape that the core takes up (we choose $\mathscr{l}=3/4$ for Fig. \ref{fig:experimentalcomparisonHeights}). We then select a volume-conserving cubic polynomial $P(r)$ to connect this core to the contact line $r=r_{f\infty}$. The equation is given as
\begin{equation}
\begin{gathered}
  \mathscr{h}(r) =\sqrt{\dfrac{2B}{B+1}}
  \begin{cases}
    \sqrt{\left(c + r_{f\infty} - r\right)}, & r < \mathscr{l}r_{f\infty}, \\
     P(r), & \mathscr{l} r_{f\infty} \leq r \leq r_{f\infty}, \\
    0, & r > r_{f\infty},
  \end{cases}\\
  P{(r)}=\dfrac{\left(r_{f\infty} - r\right)^2 \left[2c\left(2r + r_{f\infty}-3\mathscr{l} r_{f\infty}\right) + (1-\mathscr{l})r_{f\infty}\left(3r + 2r_{f\infty}-5\mathscr{l}r_{f\infty}\right)\right]}{2(1-\mathscr{l})^3 r_{f\infty}^3\sqrt{c + (1-\mathscr{l})r_{f\infty}}},
  \end{gathered}
\end{equation}
where $c$, the horizontal translation, is fixed by volume conservation $2\pi\int_0^{r_{f\infty}} \mathscr{h} r\diff r = 1$. The droplet initially yields only beneath the cubic region, and as it slumps, the yield surface footprint slowly migrates towards the centre of the droplet. This behaviour is exhibited in Fig. \ref{fig:newIC}. 
A decrease in the central-half-averaged thickness becomes apparent at $t\approx18$, as the yield surface reaches the central portion of the droplet. Local irreversible deformation can precede an observed change in central height, and initially peripheral yielded regions can eventually migrate inwards and incite appreciable spreading.

This example demonstrates that an initially unyielded core can delay central slumping through viscoplasticity and geometry alone, (c.f.~\cite{woodbridge2026spreading,woodbridge2026yielded}). 
Because the core was chosen to be a marginal profile on the onset of yielding, an increase in forcing acceleration could cause the core to yield during the first oscillation. These results isolate a geometrical contribution to delayed slumping that can exist without elasticity, and support the results of Woodbridge \emph{et al.}~\cite{woodbridge2026spreading} that indicate significant deformation is critically onset depending primarily on a balance between gravitational and yield stresses. 

The post re-organisation Deborah numbers are $0.0112$, $0.00994$ and $0.00870$ for sub-plots (a), (b) and (c) of Fig. \ref{fig:experimentalcomparisonHeights}, respectively, so each experiment should be reaching the viscoplastic regime once the elastic modulus reaches its post-fluidisation value. In (a) and (b) the viscoelastic oscillations subside over experimental timescales.

Lastly, the potential influence of slip deserves acknowledgement, which is prevalent in flows of complex fluids when the size of the system is comparable to the slip length~\cite{barnes1995review}, and can result in rapid spreading beyond the predicted no-slip arrested states~\cite{jalaal2015slip}. It is unclear which exact slip law prevails in these experiments, or indeed how relevant slip effects are. Further analysis of Navier slip is presented in Appendix \ref{App:slip} and it is shown that if the slip length is comparable to the droplet height then the material will not spread past the arrested state in \S\ref{sectarrested}. However, for a large enough slip length, the inertial terms of the model (\ref{momentumFinal}) must be reinstated because the velocity is no longer order $\alpha$ and so is not asymptotically small. These inertial corrections have the potential to advance material beyond its low-inertia arrested state~\cite{liu2018axisymmetric,walker2026viscoplastic}. 

\section{Conclusion} \label{conclusion}

This study has illustrated the dynamics of a shallow, axisymmetric droplet of elasto-viscoplastic material, subject to gravity and surface tension, atop a thin layer of the same material, which vibrates on a vertically oscillating no-slip plate. When the oscillatory Reynolds number is small, the constitutive law becomes viscoplastic. The governing equation for the free surface reduces to a single nonlinear partial differential equation which is identical to that for a viscoplastic droplet spreading under a modified gravity $g \mapsto g+ W_0 \Omega \cos{(\Omega t)}$. For relatively strong forcing, $W_0 \Omega>g$, free-surface waves can form as the droplet accelerates downwards, but plasticity can suppress their onset. An early-time reshaping regime, and a late-time relaxation regime are delineated, the latter occurring when the droplet is close to its arrested shape. This final shape is identical to a viscoplastic droplet that arrests on a stationary plate with increased gravity, $g \mapsto g+ W_0 \Omega$. The final shape is approached asymptotically with decay rate $(Re\,t)^{-2/3}$, which is a slower decay than due to gravity alone, because the vibrational droplet only yields in the vicinity of its maximum stress for progressively shorter times each oscillation. 

Our viscoplastic model is compared to experimental results reported by Garg \emph{et al.}~\cite{juel2021fluidisation} for vibrating droplets of chocolate. Since chocolate is significantly elastic before it is sufficiently stressed, viscoelastic oscillations can be observed in the experimental data at early times, driven by elastic memory terms that are neglected in our study. Once chocolate fully undergoes its mesoscopic reorganisation, elasticity becomes insignificant, and the flow is approximately viscoplastic. However, the eventual viscoplastic regime is only observed for experiments with sufficiently large vibrational acceleration; perceptible slumping of the central-half of the deposit may be delayed or entirely suppressed for small accelerations. We suggest that this may be due to initial droplet geometry, which can delay central slumping even in a purely viscoplastic material. We construct an example that yields in the droplet periphery while an initially unyielded core remains stationary; central slumping develops as the yielded region advances inwards. Increasing the forcing incites motion in the core earlier. 

\section*{Acknowledgements}
The authors would like to thank Prof. Anne Juel for valuable discussions.
The authors acknowledge the support of the Melbourne Research Scholarship. This research was supported by The University of Melbourne’s Research Computing Services and the Petascale Campus Initiative. E.M.H. acknowledges support from the Australian Research Council through a Discovery Early Career Researcher Award (DECRA:DE240100755). D.R.B. was supported by a Symbiosis in Aquatic Systems grant from the Gordon and Betty Moore Foundation (Grant 9351), and a Future Fellowship (FT250100040) from the Australian Research Council.

\section*{Data availability}
Example code for the numerical method is available in a repository \cite{walker2026vibrating}.

\section*{Conflicts of interest}
The authors declare no conflict of interest.

\appendix

\section{The influence of the Herschel-Bulkley index} \label{app:HBindex}

\begin{figure} 
\centering
    \includegraphics[width=14.5cm]{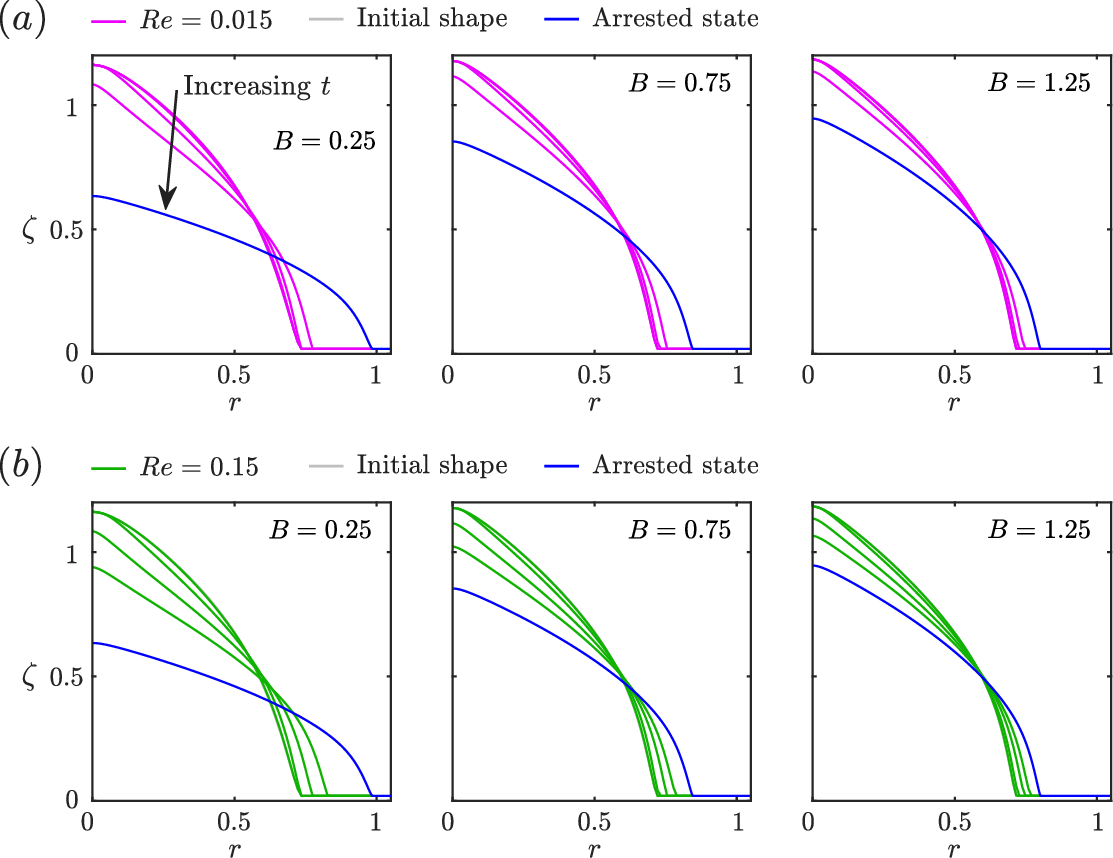}
    \caption{The free-surface profile for a Herschel-Bulkley fluid with $N=0.25$ at $t=(1-1/4)\pi, (19-1/4)\pi, (199-1/4)\pi, (1999-1/4)\pi$ for $Bo=1000$, $\mathscr{h}_p=0.02$, $B=0.25,0.75,1.25$ for (a) $Re=0.015$ and (b) $Re=0.15$. The magenta lines (a) are the numerical solution to (\ref{lowalphaheightHB}) for $Re=0.015$, while the green lines are the numerical solution to (\ref{lowalphaheightHB}) for $Re=0.15$.} 
    \label{9figsHB}
\end{figure}

When the power-law index, $N$ of yielded material is no longer unity, the constitutive law for $\alpha\ll 1$ and $\varepsilon \ll 1$, equation (\ref{finalconstitutive}), is replaced with the Herschel-Bulkley law~\cite{herschel1926konsistenzmessungen}
\begin{equation} \label{HBconstitutive}
\begin{aligned}
    \tau&=\frac{1}{\alpha^N} \abs{\frac{\partial u}{\partial \zeta}}^{N-1} \frac{\partial u}{\partial \zeta} + B \sgn{\left(\frac{\partial u}{\partial \zeta}\right)} & \quad \text{for} \ \ \abs{\tau} > B &, \\
    \frac{\partial u}{\partial \zeta} &= 0 & \quad \text{for} \ \ \abs{\tau} \leq B&.
\end{aligned}
\end{equation}
Here, $\alpha$ must be re-defined as $\alpha={L}/{W_0} \left({\rho H^2 W_0 \Omega}/{K L}\right)^{1/N},$ where $K$ is the consistency. For simplicity we consider the case where $\beta=0$.
The free-surface evolution equation (\ref{lowalphaheight}) generalises to
\begin{equation} \label{lowalphaheightHB}
    \frac{\partial \mathscr{h}}{\partial t} = \begin{aligned}[t]
    &\frac{Re N}{r(1+N) (1+2N)}\sgn{\left\{(B+\cos t) \frac{\partial \mathscr{h}}{\partial r} - \frac{1}{Bo}\frac{\partial}{\partial r} \left[\frac{1}{r}\frac{\partial}{\partial r}\left(r \frac{\partial \mathscr{h}}{\partial r}\right)\right]\right\}}\\
    &\times\frac{\partial}{\partial r} \left\{r \abs{(B+\cos t) \frac{\partial \mathscr{h}}{\partial r} - \frac{1}{Bo}\frac{\partial}{\partial r} \left[\frac{1}{r}\frac{\partial}{\partial r}\left(r \frac{\partial \mathscr{h}}{\partial r}\right)\right]}^{1/N} Y^{1+1/N} \left[(1+2N)\mathscr{h}-N Y\right]\right\},
    \end{aligned}
\end{equation}
with the yield surface defined as in equation (\ref{lowalphayieldsurf}).
Results for the evolution of the free-surface profile are presented in Fig. \ref{9figsHB}, captured at $t=(1-1/4)\pi, (19-1/4)\pi, (199-1/4)\pi, (1999-1/4)\pi$ for $(Re, B) \in \{0.015, 0.15\} \times \{0.25, 0.75, 1.25\}$, $Bo=1000$ and $N=0.25$.
In addition to slowing the spreading compared to the $N=1$ case, a decrease in the Herschel-Bulkley index also suppresses the growth of free-surface waves (see the $B=0.25$ case in comparison to that of Fig. \ref{9figsRe015}). 

At early times for $N<1$ (i.e. shear thinning), the droplet appears to spread primarily from its outer sides while the pointed tip about $r=0$ persists longer than in the case $N=1$.  
It may be the case that the shear-thinning post-yield rheology of Carbopol aids the persistence of pointed droplet profiles observed in the experiments of~\cite{juel2021fluidisation} (for which $N\approx 0.5$, and of~\cite{woodbridge2026spreading}, for which $0.28\lesssim N\lesssim 0.38$).

\section{The influence of Navier-slip on the late-time approach} \label{App:slip}

Slip can play a significant role in viscoplastic flows~\cite{barnes1995review}. If, instead of the no-slip condition of (\ref{BCs}), we impose the Navier-slip condition at the base
\begin{equation}
    u(r,0,t)=\mathscr{l} \frac{\partial u}{\partial \zeta}(r,0,t), \quad \mathscr{l}=\frac{l}{H}
\end{equation}
where $l$ is the slip length and $\mathscr{l}$ is its dimensionless counterpart, the Herschel-Bulkley form of the governing equation in the absence of solvent ($\beta=0$), becomes (see \ref{lowalphaheightHB})
\begin{equation} \label{lowalphaheightHBSLIP}
    \frac{\partial \mathscr{h}}{\partial t} = \begin{aligned}[t]
    &\frac{Re N}{r(1+N) (1+2N)}\sgn{\left\{(B+\cos t) \frac{\partial \mathscr{h}}{\partial r} - \frac{1}{Bo}\frac{\partial}{\partial r} \left[\frac{1}{r}\frac{\partial}{\partial r}\left(r \frac{\partial \mathscr{h}}{\partial r}\right)\right]\right\}}\\
    &\times\frac{\partial}{\partial r} \left\{r \abs{(B+\cos t) \frac{\partial \mathscr{h}}{\partial r} - \frac{1}{Bo}\frac{\partial}{\partial r} \left[\frac{1}{r}\frac{\partial}{\partial r}\left(r \frac{\partial \mathscr{h}}{\partial r}\right)\right]}^{1/N} \right. \\
    &\left. \qquad \quad \ \times Y^{1/N} \left[(1+2N)\left(Y+\frac{\mathscr{l}(1+N)}{N}\right)\mathscr{h}-N Y^2\right]\right\},
    \end{aligned}
\end{equation}
which is valid provided that in addition to $\alpha \ll 1$, we have $\mathscr{l}\alpha \ll 1$. In numerically integrating (\ref{lowalphaheightHBSLIP}), we find that Navier-slip does not cause the droplet to spread past the predicted hydrostatic arrested state (for $N<2$), as the forcing is entirely vertical.

\begin{figure} 
\centering
    \includegraphics[width=7.5cm]{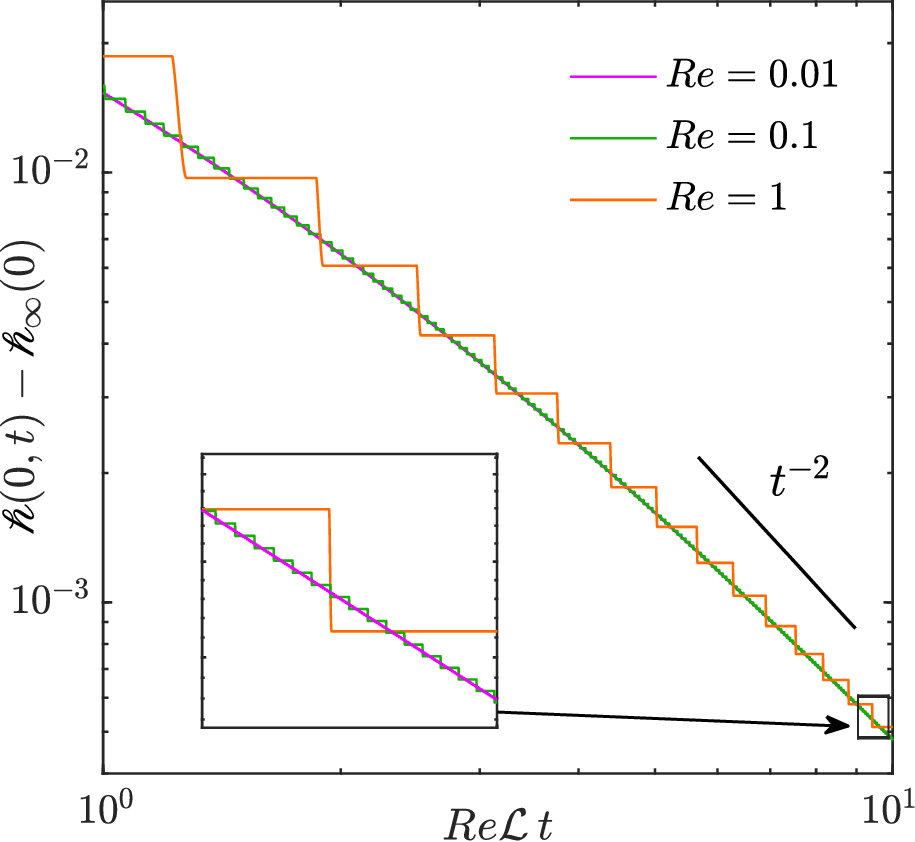}
    \caption{The temporal decay of height perturbations at $r=0$ for late times, plotted against the effective time $Re \mathscr{l} t$. The curves correspond to $Re=0.01, 0.1, 1$.}
    \label{fig:tminustwo}
\end{figure}

The late-time approach to the arrested state can be substantially different when there is slip, however.
When the yield surface decays to the point where it is much smaller than the slip length $Y\ll (1+N)\mathscr{l}/N$, the slip term in \eqref{lowalphaheightHBSLIP} becomes the dominant transport mechanism. The flux in (\ref{lowalphaheightHBSLIP}) scales as
\begin{equation} \label{scalingUSLIP}
    Q \sim \mathscr{l}Re Y^{1/N}.
\end{equation}
Alongside the identical late-time scalings (\ref{scalingT}), some algebra reveals the long-time decay of a perturbation to the arrested state
\begin{equation}
    \tilde{\mathscr{h}} \sim (Re \mathscr{l} t)^{-2N/(2-N)},
\end{equation}
for a Herschel-Bulkley fluid with $N<2$. For the case $N=1$, $\mathscr{h}_p=0$, $B=1$, $\mathscr{l}=0.1$, and $Bo\rightarrow \infty$, the resulting $t^{-2}$ decay is exhibited in Fig. \ref{fig:tminustwo}.

The analysis for $N \geq 2$ is beyond the scope of this paper, but it may be the case that slip can de-stabilise viscoplastic final shapes. Additionally, for particularly small values of $\mathscr{l}$, the late-time trajectories can appear to be following the $(Re\,t)^{-2N/(N+2)}$ decay law before diverting to the $(Re \mathscr{l} t)^{-2N/(2-N)}$ asymptotic as the yield surface becomes thin. This transition occurs when $t\sim \mathscr{l}^{-(2+N)/2N}/Re$.

In order to make a material difference to the arrested state, the slip length is required to be significant compared to the height of the droplet: $\mathscr{l} \alpha \geq \mathcal{O}{(1)}$. In this instance, the low-$\alpha$ expansion of \S\ref{subsectlowalpha} is no longer valid because $u$ is no longer small: elastic terms must be retained in the constitutive law (\ref{lubricationSaramito}) and inertial terms are no longer sub-leading order in the momentum equation (\ref{momentumFinal}). Elasticity notwithstanding, inertia is shown to alter viscoplastic arrested states~\cite{liu2016dambreaks,walker2026viscoplastic} and may cause the droplet to spread beyond the low-inertia result (\ref{eq:finalshape}) in this paper.

\section{The shallow elasto-viscoplastic constitutive law} \label{app:elasticlaw}
This appendix explores the shallow Saramito-Bingham model in the case where, instead of neglecting terms of order $\alpha Wi$ in the constitutive law (\ref{lubricationSaramito}), we retain them. We still assume that $\alpha \ll 1$ and that the elastic memory terms of order $\mathcal{O}{\left(De \right)}$ are negligible. In this case, some algebra reveals that the extensional stress $\tau_{rr}$ can be expressed as
\begin{equation}
    \tau_{rr}=2 \alpha Wi \tau_{rz}^2,
\end{equation}
in the yielded region. There is no equation closing the definition for $\tau_{rr}$ below yield. The other extensional stresses $\tau_{\zeta\zeta}$ and $\tau_{\theta\theta}$ are still $\mathcal{O}{(\varepsilon)}$ in the yielded region, so elasticity remains relevant to the constitutive law through the generation of normal-stress differences. More precisely, the extensional stress $\tau_{rr}$ remains important in the yield criterion, but does not influence the momentum equation to leading order in $\mathcal{O}{(\varepsilon)}$ -- see equation (\ref{fullnondimgovn}). The yield condition is
\begin{equation} \label{elasticyieldcrit}
    \frac{1}{3}\left(2 \alpha Wi \tau_{rz}^2\right)^2 + \tau_{rz}^2 > B^2,
\end{equation}
which can be rearranged into a modified viscoplastic-like criterion as
\begin{equation} \label{scaledYieldCrit}
    \abs{\tau_{rz}}>\frac{\sqrt{6}}{4 \alpha Wi} \sqrt{-1+\sqrt{1+\frac{16 \alpha^2 Wi^2 B^2}{3}}}
    \sim \begin{cases}
    B \left[1-2\left(\alpha Wi B\right)^2/3\right] & \alpha Wi \ll 1 \\
    \left({3}/{4}\right)^{1/4} \sqrt{{B}/{\alpha Wi}}  & \alpha Wi \gg 1
\end{cases}.
\end{equation}
Thus, at a given shear stress, the extensional contribution promotes yielding without influencing the intrinsic yield stress of the material -- elastic stress can budge an otherwise unyielded droplet above its yield threshold. This finding is equivalent to that derived by Fonte \& Poole~\cite{fonte2026appropriate}, which states that elastic normal stresses lower the critical shear stress required to satisfy the yield condition in simple shear flow.

Elastic normal stresses therefore enhance yielding -- and thus, spreading -- in a distinguished regime where elastic memory is absent. The studies of~\cite{woodbridge2026spreading} indicate that the presence of elasticity actually holistically inhibits spreading and yielding, and thus there are competing elastic effects in these configurations. The full finite-aspect-ratio dynamics also involve stress history, yielded-region connectivity, normal-stress gradients, hoop stresses, and normal tractions at the surface, all of which could suppress yielding in comparison to normal-stress differences.

\bibliography{apssamp}
\end{document}